\documentclass[prd,aps,superscriptaddress,twocolumn,nofootinbib,floatfix,longbibliography,9pt]{revtex4-2}
\usepackage{graphicx}
\usepackage{dcolumn}
\usepackage{bm}
\usepackage{subcaption}
\usepackage{float}
\usepackage{multirow}
\usepackage{booktabs}
\usepackage{amsmath}
\usepackage{cases}
\usepackage{latexsym,amssymb}
\usepackage[mathscr]{eucal}
\usepackage[switch*]{lineno}
\usepackage{array}
\usepackage{cuted}
\usepackage{epsfig}
\usepackage[T1]{fontenc}
\usepackage{amssymb}
\usepackage[bookmarks=true,colorlinks=true,linkcolor=blue,urlcolor=blue,citecolor=blue,hyperindex=true,hypertexnames=false]{hyperref}

\begin{document}

\title{Phase Transitions and Joule-Thomson Expansion of a Charged Black Hole in Conformal Killing Gravity}

\author{Yu-Wei Jiang}
\affiliation{School of Physics and Astronomy, China West Normal University,
Nanchong 637009, China}

\author{Zhong-Wen Feng}
\email{zwfengphy@163.com}
\affiliation{School of Physics and Astronomy, China West Normal University,
Nanchong 637009, China}

\author{Long-Xiang Li}
\affiliation{School of Physics and Astronomy, China West Normal University, Nanchong 637009, China}

\author{Qiu-Zi Gao}
\affiliation{School of Physics and Astronomy, China West Normal University, Nanchong 637009, China}

\author{Xia Zhou}
\affiliation{School of Physics and Astronomy, China West Normal University, Nanchong 637009, China}


\begin{abstract}
We investigate the thermodynamic phase transitions, critical behavior, and Joule-Thomson expansion of a charged black hole in conformal Killing gravity (CKG). Treating the CKG parameter as an independent thermodynamic variable, we establish the extended first law and Smarr relation. We find that candidate critical points with positive temperature and pressure exist only for $-4\leq\tilde{\lambda}\leq1$. For $0<\tilde{\lambda}<1$, two candidate critical branches emerge with distinct thermodynamic stability properties. The small-radius branch corresponds to the conventional small/large black hole critical point, whereas the large-radius branch limits the existence of the locally stable large black hole branch. The two candidate critical branches merge at $\tilde{\lambda}=1$, where the critical isotherm develops a quartic minimum and the stability structure required for phase coexistence disappears. Nevertheless, the conventional critical points retain the mean-field critical exponents. For Joule-Thomson expansion, the inversion curve has a nonzero lower pressure bound for $\tilde{\lambda}>108$ and becomes nonmonotonic for $\tilde{\lambda}<-324$. We derive the conditions under which an isenthalpic curve intersects a single inversion curve twice, leading to successive stages of heating, cooling, and reheating. These results show that the CKG correction alters both the equilibrium phase structure of the charged black hole studied here and its heating and cooling behavior during isenthalpic expansion.
\end{abstract}

\maketitle
\allowdisplaybreaks[4]

\section{Introduction}
\label{sec1}
Black hole thermodynamics provides an important avenue for understanding the interplay between gravity, quantum theory, and thermodynamics~\cite{Bardeen:1973gs,Bekenstein:1973ur,Hawking:1974sw,Wald:1993nt}. In particular, in the extended phase space, where the cosmological constant is interpreted as thermodynamic pressure and the black hole mass as enthalpy, the equation of state, phase transitions, and critical behavior of black holes can be investigated within a unified framework~\cite{Kastor:2009wy,Dolan:2010ha,Dolan:2011xt,Kubiznak:2016qmn}. A prominent example is the small/large black hole phase transition of charged anti-de Sitter (AdS) black holes, which is analogous to the liquid-gas phase transition of a van der Waals fluid~\cite{Chamblin:1999tk,Chamblin:1999hg,Kubiznak:2012wp}. Extensions of these studies to Gauss-Bonnet gravity, nonlinear electrodynamics, and massive gravity have revealed a richer phase structure and a variety of critical phenomena~\cite{Cai:2013qga,Hendi:2012um,Xu:2015rfa}, including reentrant phase transitions and triple points~\cite{Altamirano:2013ane,Wei:2014hba}, as well as multicritical phenomena involving multiple black hole phases in nonlinear electrodynamics and Lovelock gravity~\cite{Tavakoli:2022kmo,Wu:2022plw}. Studies of regular AdS black holes and black holes surrounded by dark fluids have further shown that curvature corrections and matter distributions can modify the equation of state and critical behavior~\cite{Hennigar:2025yqm,Li:2023zfl}. Taking charged AdS black holes as a reference, we aim to understand how corrections to general relativity affect the location and number of critical points and how these changes influence the coexistence of small and large black holes.

Conformal Killing gravity (CKG), proposed by Harada, provides a theoretical framework for investigating this question~\cite{2308.02115,2308.07634}. In this theory, the original third-order field equations can be reformulated as second-order Einstein equations supplemented by a divergence-free conformal Killing tensor, thereby simplifying the construction of static and spherically symmetric solutions~\cite{2308.06803,2406.12511}. The charged black hole solutions have been obtained, and the coupling of CKG to nonlinear electrodynamics and scalar fields has also been investigated~\cite{2310.19508,2405.09702}. For a negative cosmological constant, the charged black hole solution considered in this work reduces to the standard Reissner-Nordstr\"om-AdS (RN-AdS) solution when $\lambda=0$. For nonzero $\lambda$, the CKG correction dominates at large radii, and the spacetime is no longer asymptotically AdS. Taking the $\lambda=0$ solution as a reference, we can therefore investigate how this modification of the spacetime geometry affects the phase structure of the charged black hole.

Comparing the phase structure at different values of $\lambda$ first requires specifying the thermodynamic pressure. Ghaffari and Luciano defined an effective pressure from the radial and transverse pressures of the anisotropic dark fluid and used it to study the heat capacity, free energy, and thermodynamic stability of charged CKG black holes~\cite{2505.06560,2409.18663}. For $\lambda\neq0$, this effective pressure depends on the horizon radius, so holding it fixed and holding the cosmological constant fixed correspond to different thermodynamic processes. Ladghami et al.\ instead adopted the extended phase space definition $P=-\Lambda/(8\pi)$ and treated $\lambda$ as an independent variable. They found that critical behavior can occur for positive $\lambda$ even in the uncharged case~\cite{Ladghami:2026CKG}. For charged solutions, Chen et al.\ further used thermodynamic topology to examine how the sign of $\lambda$ affects the stability of the black hole branches~\cite{2506.03695}.

In this work, we adopt $P=-\Lambda/(8\pi)$ so that the charged black hole with different values of $\lambda$ can be compared with RN-AdS black holes using the same definition of pressure. Within this framework, we first determine the location and number of candidate critical points from the equation of state. For $\lambda>0$, the black hole temperature at fixed pressure can decrease with increasing horizon radius in the large-radius regime, and two candidate critical points can emerge within a certain parameter range. In the limit $\lambda\to0$, the small-radius branch approaches the RN-AdS critical point, whereas the critical radius of the large-radius branch diverges. Having determined the conditions under which these two branches merge, we then examine their relation to the actual phase transition~\cite{1208.6251,Wei:2021vdx,Bai:2022klw}. To this end, we examine the local thermodynamic stability of the black hole branches using the heat capacity at constant pressure and investigate the coexistence of small and large black holes by identifying intersections of the Gibbs free energy branches along representative isobars. We further calculate the critical exponents associated with this phase transition to determine whether the mean-field scaling behavior of RN-AdS black holes is preserved~\cite{Kubiznak:2012wp}.

The effects of CKG corrections on the temperature of large black holes can also be explored through Joule-Thomson expansion. Classical charged AdS black holes can undergo a transition from heating to cooling as the pressure decreases along an isenthalpic curve~\cite{Okcu:2016tgt}. Studies of Joule--Thomson expansion have been extended to Kerr-AdS black holes, higher-dimensional charged AdS black holes, and black holes in Gauss-Bonnet gravity, gravity's rainbow, and nonlinear electrodynamics~\cite{Okcu:2017qgo,Mo:2018qkt,Lan:2018nnp,Yekta:2019wmt,2009.02172,Kruglov:2022lnc}. Recent studies have also investigated Joule-Thomson inversion curves for black holes in modified gravity, quantum-corrected Kiselev spacetimes, and regular BTZ-like black holes~\cite{Chaudhary:2022sfg,Yasir:2023qho,MoraisGraca:2021ife,Ditta:2022fjz}. Inversion curves with multiple branches have been found for black holes in quasitopological electrodynamics and for quantum-corrected black holes~\cite{2206.06018,2504.06907}. For the charged black hole in CKG at positive temperatures, the horizon radius increases as the pressure decreases along an isenthalpic curve. When the CKG parameter is negative, the CKG contribution to the temperature is positive and grows as the horizon expands. This raises the question of whether this contribution can cause the black hole to heat up again after a period of cooling as the pressure continues to decrease, even in the parameter regime where the conventional small-large black hole critical point is absent. In this work, we derive the condition under which the inversion curve becomes nonmonotonic and show that a single isenthalpic curve can cross it twice, giving rise to successive stages of heating, cooling, and reheating.

The remainder of this paper is organized as follows. In Sec.~\ref{sec2}, we introduce the charged black hole solution in CKG and present the first law of black hole thermodynamics and the Smarr relation in the extended phase space, where the cosmological constant is interpreted as thermodynamic pressure. In Sec.~\ref{sec3}, we analyze the emergence and merger of the critical branches, investigate phase coexistence and local thermodynamic stability using the Gibbs free energy and heat capacity at constant pressure, and calculate the critical exponents of the conventional critical point. In Sec.~\ref{sec4}, we investigate the Joule-Thomson inversion curves and isenthalpic expansion paths and discuss the conditions under which reheating occurs in the low-pressure regime. Finally, in Sec.~\ref{sec:conclusion}, we summarize our main results.

\section{Charged black hole  in conformal Killing gravity and its thermodynamics}
\label{sec2}
In four-dimensional conformal Killing gravity, the field equations can be written as~\cite{2308.02115,2308.06803,2406.12511}
\begin{align}
\label{eq1}
H_{\alpha\mu\nu}=8\pi T_{\alpha\mu\nu},
\end{align}
where the geometric tensor $H_{\alpha\mu\nu}$ and the matter tensor $T_{\alpha\mu\nu}$ are defined  as 
\begin{align}
\label{eq2}
H_{\alpha\mu\nu}&=\nabla_{\alpha}R_{\mu\nu}+\nabla_{\mu}R_{\nu\alpha}+\nabla_{\nu}R_{\alpha\mu}
\nonumber\\
&-\frac{1}{3}\left(g_{\mu\nu}\partial_{\alpha}R+g_{\nu\alpha}\partial_{\mu}R+g_{\alpha\mu}\partial_{\nu}R\right),\\
\label{eq3}
T_{\alpha\mu\nu}&=\nabla_{\alpha}T_{\mu\nu}+\nabla_{\mu}T_{\nu\alpha}+\nabla_{\nu}T_{\alpha\mu}
\nonumber\\
&-\frac{1}{6}\left(g_{\mu\nu}\partial_{\alpha}T+g_{\nu\alpha}\partial_{\mu}T+g_{\alpha\mu}\partial_{\nu}T\right),
\end{align}
where $R_{\mu\nu}$ and $R$ are the Ricci tensor and Ricci scalar, respectively, $T_{\mu\nu}$ is the energy-momentum tensor, and $T=g^{\mu\nu}T_{\mu\nu}$ in Eq.~\eqref{eq3} denotes its trace. The tensors defined in Eqs.~\eqref{eq2} and~\eqref{eq3} are completely symmetric in all three indices. The contracted Bianchi identity implies $g^{\mu\nu}H_{\alpha\mu\nu}=0$, while the matter tensor satisfies $g^{\mu\nu}T_{\alpha\mu\nu}=2\nabla_{\mu}T^{\mu}{}_{\alpha}$. Thus, contracting the field equations~\eqref{eq1} yields the conservation law for the energy-momentum tensor, $\nabla_{\mu}T^{\mu}{}_{\alpha}=0$.

To describe a static, spherically symmetric charged black hole, we consider the Maxwell field as the matter source, with the energy-momentum tensor given by
\begin{align}
\label{eq4}
T_{\mu\nu}=\frac{1}{4\pi}
\left(F_{\mu\rho}F_{\nu}{}^{\rho}-\frac{1}{4}g_{\mu\nu}F_{\rho\sigma}F^{\rho\sigma}\right),
\end{align}
where $F_{\mu\nu}=\partial_\mu A_\nu-\partial_\nu A_\mu$ is the electromagnetic field strength tensor. We consider a static, spherically symmetric solution with a line element of Schwarzschild form,
\begin{align}
\label{eq5}
{\rm d}s^{2}=-f(r){\rm d}t^{2}+\frac{{\rm d}r^{2}}{f(r)}+r^{2}\left({\rm d}\theta^{2}+\sin^{2}\theta\,{\rm d}\phi^{2}\right).
\end{align}
For a purely electric configuration, the Maxwell equations $\nabla_\mu F^{\mu\nu}=0$ yield the radial electric field $E(r)=Q/r^{2}$, where $Q$ is the electric charge of the black hole. Substituting the electric field and the metric~\eqref{eq5} into the field equations~\eqref{eq1}, we obtain a third-order differential equation for $f(r)$~\cite{2406.12511},
\begin{align}
\label{eq6}
r^{3}f'''(r)-2r^{2}f''(r)-2rf'(r)+8f(r)=8-\frac{24Q^{2}}{r^{2}},
\end{align}
where primes denote derivatives with respect to $r$. Solving Eq.~\eqref{eq6} gives~\cite{2310.19508,2406.12511}
\begin{align}
\label{eq7}
f(r)=1-\frac{2M}{r}+\frac{Q^{2}}{r^{2}}-\frac{\Lambda}{3}r^{2}-\frac{\lambda}{5}r^{4},
\end{align}
where $M$ is the mass parameter, and $\Lambda$ and $\lambda$ denote the cosmological constant and the CKG parameter, respectively. Throughout this work, we assume $\Lambda<0$. When $\lambda=0$, the metric function at large radii is dominated by the cosmological constant term, and Eq.~\eqref{eq7} reduces to the standard RN-AdS solution. For $\lambda\neq0$, even if $|\lambda|$ is small, the quartic term eventually dominates over the quadratic term at sufficiently large radii, and the spacetime is no longer asymptotically AdS. To investigate the effects of CKG corrections on the thermodynamic behavior of this charged black hole, we establish the extended thermodynamic relations based on the geometric properties of the black hole horizon. In what follows, $r_h$ denotes the black hole horizon radius, and our thermodynamic analysis is restricted to the positive-temperature branch satisfying $f(r_h)=0$ and $f'(r_h)>0$.

In the extended phase space, we adopt $P=-\Lambda/(8\pi)$, and identify the mass parameter $M$ with enthalpy~\cite{Kastor:2009wy,Dolan:2010ha,Dolan:2011xt,Cvetic:2010jb,Kubiznak:2016qmn}. On the other hand, in modified gravity theories, additional conjugate pairs can be introduced to account for the contributions of theory parameters or additional fields to the first law~\cite{Kastor:2010gq,Mai:2023ggs}. Here, we treat the CKG parameter $\lambda$ as an independent thermodynamic variable~\cite{Ladghami:2026CKG}. With this choice, fixing the pressure is equivalent to fixing the cosmological constant, allowing us to compare the effects of different values of $\lambda$ on black hole thermodynamics at the same pressure. From the horizon condition $f(r_h)=0$, we obtain
\begin{align}
\label{eq8}
M(r_h,P,Q,\lambda)=\frac{r_h}{2}+\frac{Q^{2}}{2r_h}+\frac{4\pi}{3}Pr_h^{3}-\frac{\lambda}{10}r_h^{5},
\end{align}
where $r_h$ is the radius of event horizon. The Hawking temperature follows from the surface gravity at the horizon,
\begin{align}
\label{eq9}
T=\frac{f'(r_h)}{4\pi}=\frac{1}{4\pi r_h}\left(1-\frac{Q^{2}}{r_h^{2}}+8\pi P r_h^{2}-\lambda r_h^{4}\right).
\end{align}
Above equation shows that, at fixed $P$ and $Q$, the contribution of the pressure to the temperature, $2Pr_h$, increases linearly with the horizon radius, whereas the magnitude of the CKG correction, $-\lambda r_h^{3}/(4\pi)$, grows more rapidly with $r_h$. Consequently, a positive $\lambda$ can cause the temperature to decrease with increasing horizon radius in the large-radius regime, whereas a negative $\lambda$ enhances the increase in temperature at large radii. This difference directly affects the thermodynamic branch structure discussed below.

According to the Bekenstein-Hawking area law, the entropy of the charged black hole in CKG is
\begin{align}
\label{eq10}
S=\frac{A}{4}=\pi r_h^{2},
\end{align}
where $A=4\pi r_h^{2}$ is the area of the black hole horizon. Using the Eq.~\eqref{eq8} and Eq.~\eqref{eq10}, we obtain the thermodynamic temperature by differentiating the mass
\begin{align}
\left(\frac{\partial M}{\partial S}\right)_{Q,P,\lambda}
=\frac{1}{4\pi r_h}
\left(1-\frac{Q^2}{r_h^2}+8\pi Pr_h^2-\lambda r_h^4\right),
\label{eq:thermodynamicT}
\end{align}
which agrees with the Hawking temperature determined from the surface gravity in Eq.~\eqref{eq9}. This demonstrates the consistency of the mass, entropy, and Hawking temperature when the cosmological constant is identified with thermodynamic pressure and the CKG parameter is treated as an independent thermodynamic variable.

Taking the total differential of $M=M(S,Q,P,\lambda)$ gives the extended first law,
\begin{align}
\label{eq11}
{\rm d}M=T\,{\rm d}S+\Phi\,{\rm d}Q+V\,{\rm d}P+\Psi\,{\rm d}\lambda,
\end{align}
where the electric potential $\Phi$, the thermodynamic volume $V$, and the thermodynamic quantity $\Psi$ conjugate to the CKG parameter are given by
\begin{align}
\label{eq12}
\Phi&=\left(\frac{\partial M}{\partial Q}\right)_{S,P,\lambda}=\frac{Q}{r_h},
\nonumber\\
V&=\left(\frac{\partial M}{\partial P}\right)_{S,Q,\lambda}=\frac{4\pi}{3}r_h^{3},
\nonumber\\
\Psi&=\left(\frac{\partial M}{\partial\lambda}\right)_{S,Q,P}=-\frac{r_h^{5}}{10}.
\end{align}
The cosmological constant and the CKG correction enter the first law through the conjugate thermodynamic pairs $(P,V)$ and $(\lambda,\Psi)$, respectively. Applying Euler's theorem for homogeneous functions to the mass formula~\eqref{eq8} yields the Smarr relation,
\begin{align}
\label{eq13}
M=2TS-2PV+\Phi Q-4\lambda\Psi.
\end{align}
For $\lambda=0$ and ${\rm d}\lambda=0$, Eqs.~\eqref{eq11} and~\eqref{eq13} reduce to the extended first law and the Smarr relation for RN-AdS black holes. In the following sections, we investigate the effects of the CKG parameter on black hole phase transitions, critical behavior, and isenthalpic expansion at fixed nonzero electric charge.

\section{Thermodynamic phase transitions and critical behavior of a charged black hole in conformal Killing gravity}
\label{sec3}

\begin{figure}[htbp]
\centering
\includegraphics[width=0.43\textwidth]{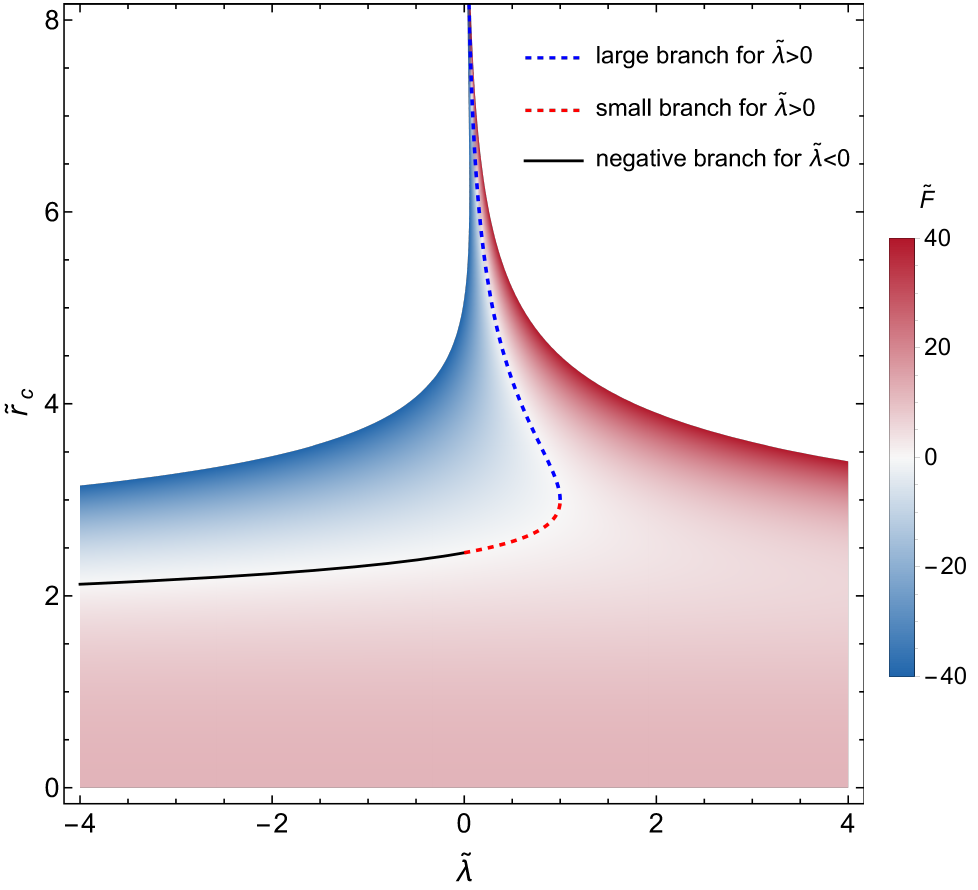}
\caption{Distribution of $\tilde{F}$ in the $\tilde{\lambda}$-$\tilde{r}_{c}$ plane.}
\label{fig:1}
\end{figure}

To investigate how CKG corrections affect the small/large black hole phase transition, we introduce the following dimensionless variables:
\begin{align}
\label{eq14}
\tilde{\lambda}=729\lambda Q^{4}, \tilde{r}=\frac{r_h}{Q}, \tilde{T}=QT, \tilde{P}=Q^{2}P, \tilde{M}=\frac{M}{Q},
\end{align}
where $Q>0$. The numerical factor $729$ in the definition of the dimensionless CKG parameter is chosen such that the two candidate critical branches merge at $\tilde{\lambda}=1$, thereby simplifying the analysis of the critical structure. Combining the Hawking temperature~\eqref{eq9} with the dimensionless variables~\eqref{eq14}, the dimensionless equation of state for the charged CKG black hole is
\begin{align}
\label{eq15}
\tilde{P}=\frac{\tilde{T}}{2\tilde{r}}-\frac{1}{8\pi\tilde{r}^{2}}+\frac{1}{8\pi\tilde{r}^{4}}+\frac{\tilde{\lambda}\tilde{r}^{2}}{5832\pi}.
\end{align}
At a given temperature, all terms in the RN-AdS equation of state decrease in magnitude with increasing horizon radius, whereas the magnitude of the CKG correction grows quadratically with the horizon radius. Consequently, even a small nonzero value of $\tilde{\lambda}$ can modify the isotherms in the large-radius regime. For a given CKG parameter $\tilde{\lambda}$, the candidate critical points are determined by the criticality conditions~\cite{Kubiznak:2012wp}
\begin{align}
\label{eq16}
\left(\frac{\partial\tilde{P}}{\partial\tilde{r}}\right)_{\tilde{T},Q,\tilde{\lambda}}=0,\quad \left(\frac{\partial^{2}\tilde{P}}{\partial\tilde{r}^{2}}\right)_{\tilde{T},Q,\tilde{\lambda}}=0.
\end{align}
Combining Eqs.~\eqref{eq15} and~\eqref{eq16}, we find that the dimensionless critical radius $\tilde{r}_{c}$ satisfies
\begin{align}
\label{eq17}
\tilde{F} =\frac{\tilde{\lambda}}{243}\tilde{r}_{c}^{6}-\tilde{r}_{c}^{2}+6=0.
\end{align}
Using the criticality conditions and the equation of state, the corresponding critical temperature, pressure, and volume are obtained as
\begin{align}
\label{eq18}
\tilde{T}_{c}&=\frac{1}{2\pi\tilde{r}_{c}}-\frac{1}{\pi\tilde{r}_{c}^{3}}+\frac{\tilde{\lambda}\tilde{r}_{c}^{3}}{1458\pi},
\nonumber\\
\tilde{P}_{c}&=\frac{1}{8\pi\tilde{r}_{c}^{2}}-\frac{3}{8\pi\tilde{r}_{c}^{4}}+\frac{\tilde{\lambda}\tilde{r}_{c}^{2}}{1944\pi},
\nonumber\\
 \tilde{V}_{c}&=\frac{V_c}{Q^3}=\frac{4\pi}{3}\tilde{r}_{c}^{3}.
\end{align}
To illustrate the effects of the CKG parameter on the critical radius and its branch structure, Fig.~\ref{fig:1} shows the distribution of $\tilde{F}$ in the $\tilde{\lambda}$-$\tilde{r}_{c}$ plane, where the curves satisfying $\tilde{F}=0$ correspond to the positive real roots of Eq.~\eqref{eq17}. For $\tilde{\lambda}<0$, the criticality equation admits only one positive real root (solid black curve), which increases with $\tilde{\lambda}$ and recovers the RN-AdS result $\tilde{r}_{c}=\sqrt{6}$ at $\tilde{\lambda}=0$. For $0<\tilde{\lambda}<1$, two branches emerge, namely, the small-radius branch $\tilde{r}_{c,\rm small}$ (dashed red curve) and the large-radius branch $\tilde{r}_{c,\rm large}$ (dashed blue curve). As $\tilde{\lambda}$ increases, the former increases while the latter decreases. Substituting the two critical radii into Eq.~\eqref{eq18} yields the corresponding critical temperatures and pressures, $(\tilde{T}_{c,\rm small},\tilde{P}_{c,\rm small})$ and $(\tilde{T}_{c,\rm large},\tilde{P}_{c,\rm large})$. Throughout the range $0<\tilde{\lambda}<1$, the critical temperature and pressure of the large-radius branch are lower than those of the small-radius branch, i.e., $\tilde{T}_{c,\rm large}<\tilde{T}_{c,\rm small}$ and $\tilde{P}_{c,\rm large}<\tilde{P}_{c,\rm small}$. The double-root condition $\tilde{F}=\partial\tilde{F}/\partial\tilde{r}_{c}=0$ shows that the two branches merge at $(\tilde{\lambda},\tilde{r}_{c})=(1,3)$. For $\tilde{\lambda}>1$, the criticality equation no longer admits positive real roots. Thus, the introduction of the CKG parameter changes the number of candidate critical points, leading to two branches of both the critical temperature and pressure for $0<\tilde{\lambda}<1$.

We focus on thermodynamic behavior at positive temperatures and restrict the cosmological constant to negative values (i.e., $P>0$). Eliminating $\tilde{\lambda}$ from Eq.~\eqref{eq18} using Eq.~\eqref{eq17}, we find that the conditions $\tilde{T}_{c}>0$ and $\tilde{P}_{c}>0$ require $\tilde{r}_{c}^{2}>3$ and $\tilde{r}_{c}^{2}>9/2$, respectively, corresponding to lower bounds of $-27$ and $-4$ on the CKG parameter. Combining these constraints with the existence condition for positive real roots, candidate critical points with positive temperature and pressure exist only in the range
\begin{align}
\label{eq19}
-4\leq\tilde{\lambda}\leq1.
\end{align}
The limiting value $\tilde{\lambda}=-4$ corresponds to vanishing critical pressure, whereas $\tilde{\lambda}=1$ corresponds to the merger of the two critical branches.

\begin{figure}[htbp]
\centering
\includegraphics[width=0.43\textwidth]{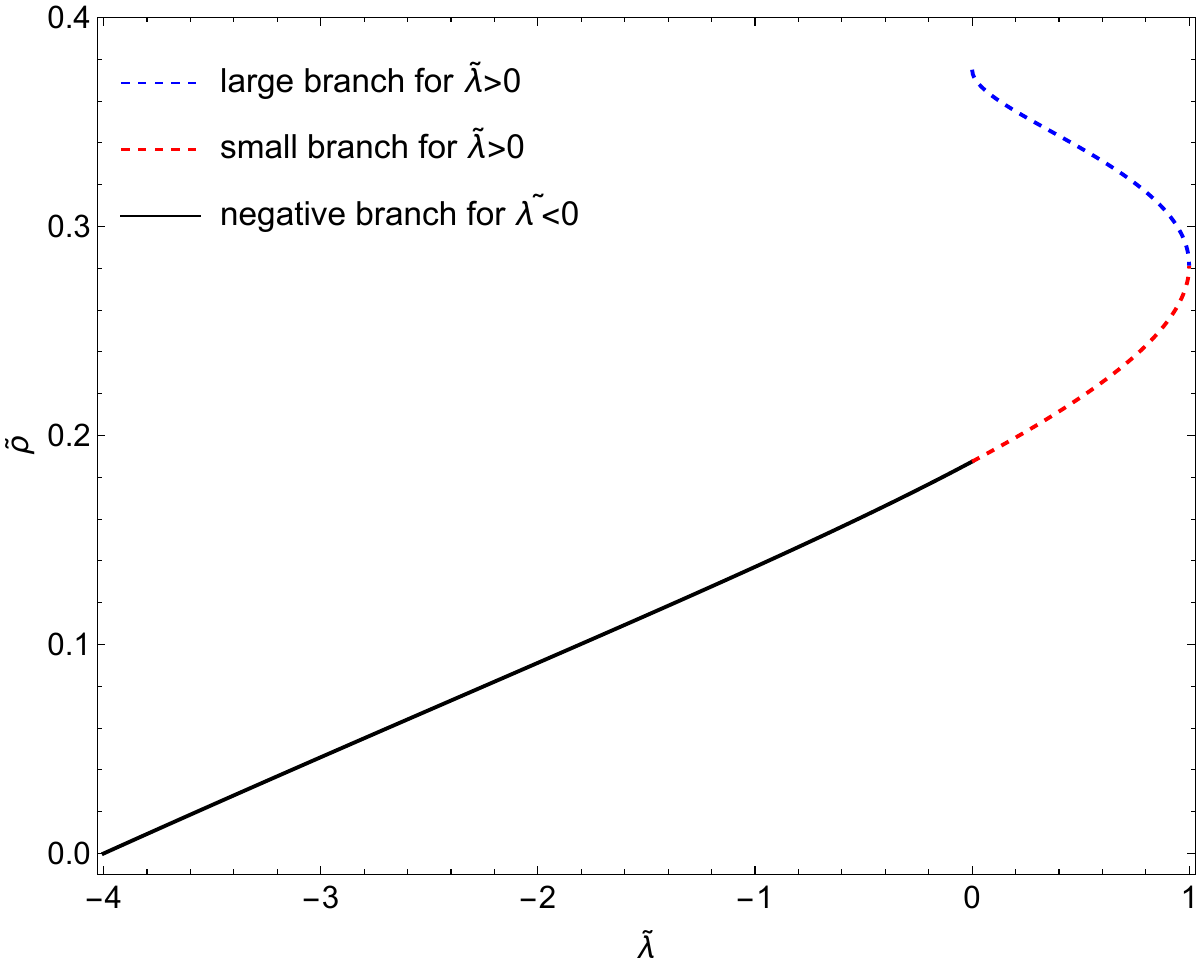}
\caption{Dimensionless critical ratio $\tilde{\rho}=\tilde{P}_{c}\tilde{r}_{c}/\tilde{T}_{c}$ as a function of the CKG parameter $\tilde{\lambda}$.}
\label{fig:2}
\end{figure}

To investigate how the CKG parameter affects the relation between the critical temperature, pressure, and radius, we define the dimensionless critical ratio
\begin{align}
\label{eq20}
\tilde{\rho}=\frac{\tilde{P}_{c}\tilde{r}_{c}}{\tilde{T}_{c}}=\frac{1}{4}\left(\frac{3-2\tilde{r}_{c}^{2}}{\tilde{r}_{c}^{2}-2+\frac{\tilde{\lambda}}{729}\tilde{r}_{c}^{6}}+3\right).
\end{align}
The dependence of this ratio on the CKG parameter over the interval $-4<\tilde{\lambda}\leq1$ is illustrated in Fig.~\ref{fig:2}.

As shown in Fig.~\ref{fig:2}, negative CKG parameters reduce the critical ratio relative to its RN-AdS value, whereas positive CKG parameters increase it. As $\tilde{\lambda}\to-4^{+}$, the critical pressure approaches zero, and so does the critical ratio. For $0<\tilde{\lambda}<1$, the critical ratio of the large-radius branch is always greater than that of the small-radius branch. The difference between the two ratios decreases with increasing $\tilde{\lambda}$, and both attain the same value of $9/32$ at $\tilde{\lambda}=1$. In the limit $\tilde{\lambda}\to0$, the critical radius of the small-radius branch approaches $\sqrt{6}$, whereas that of the large-radius branch diverges. Consequently, their critical ratios approach $3/16$ and $3/8$, respectively. The latter is merely the limiting value of the large-radius branch and does not represent an additional critical ratio for RN-AdS black holes.

\begin{figure*}[htbp]
\centering
\subcaptionbox{$\tilde{\lambda}=0$}{\includegraphics[width=0.3\textwidth]{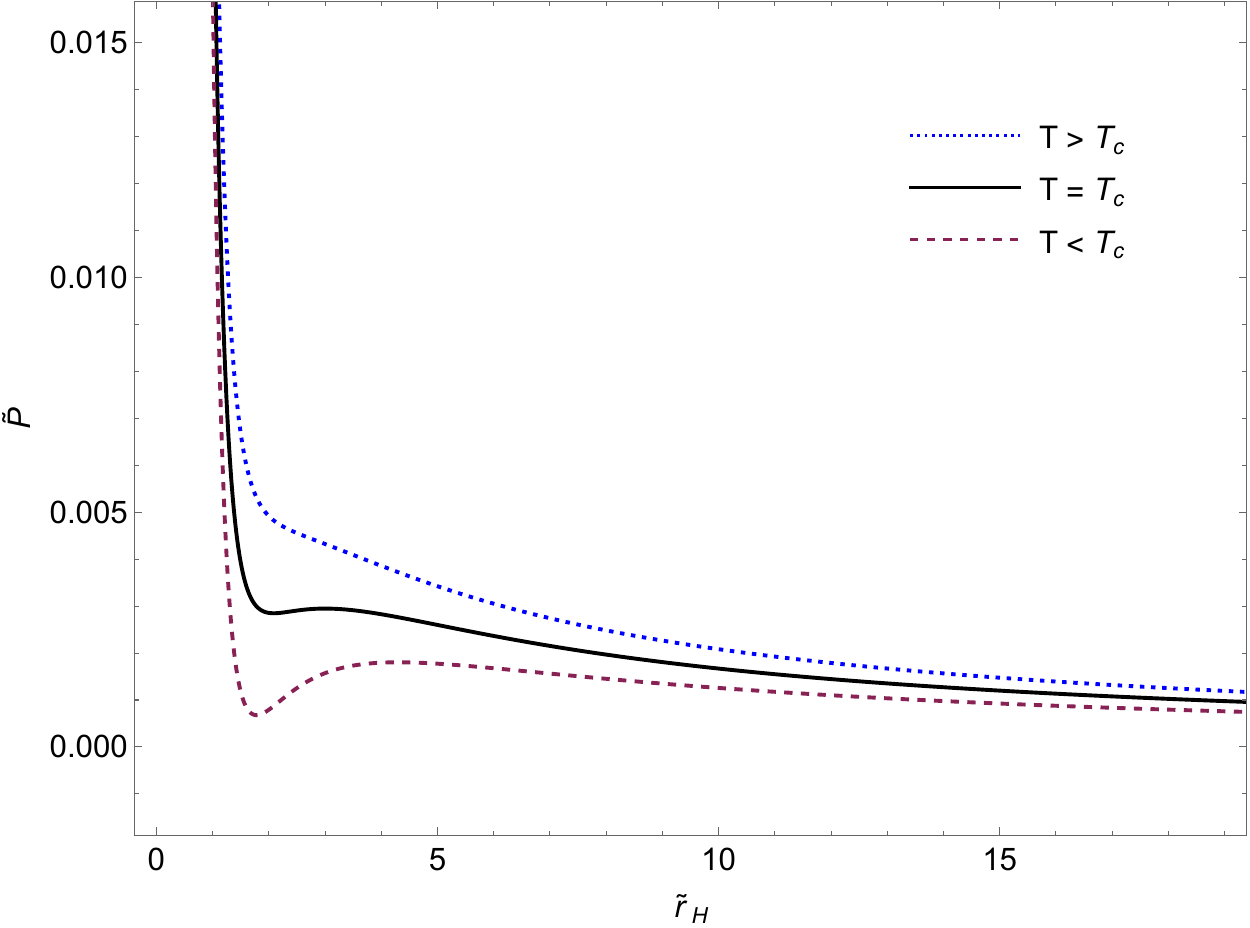}}
\subcaptionbox{$\tilde{\lambda}=0.1$}{\includegraphics[width=0.33\textwidth]{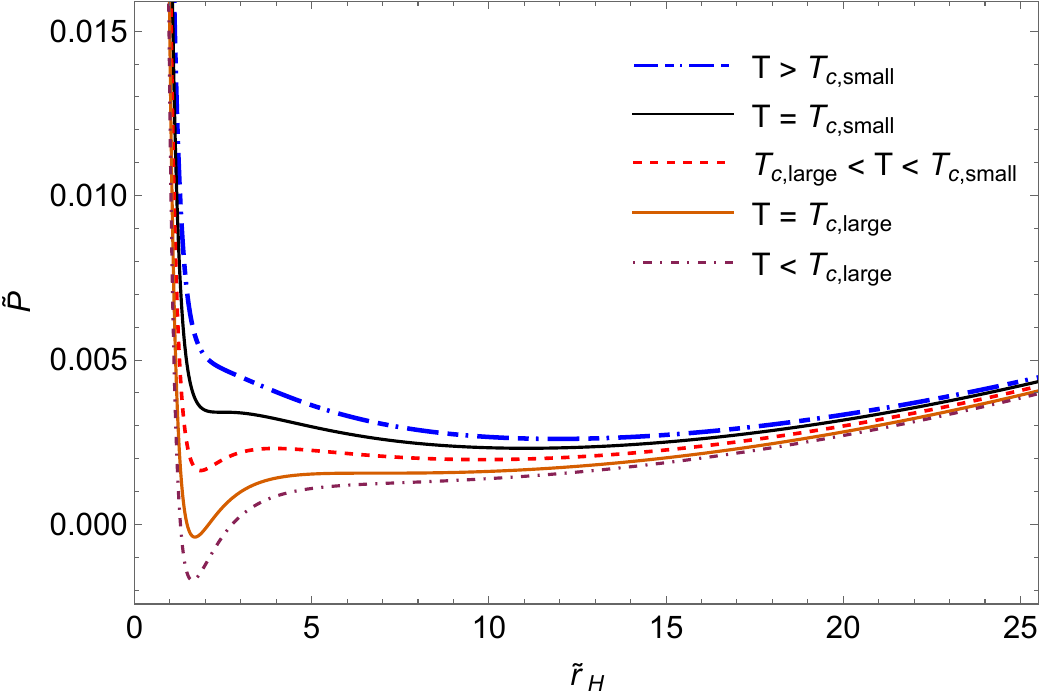}}
\subcaptionbox{$\tilde{\lambda}=1$}{\includegraphics[width=0.3\textwidth]{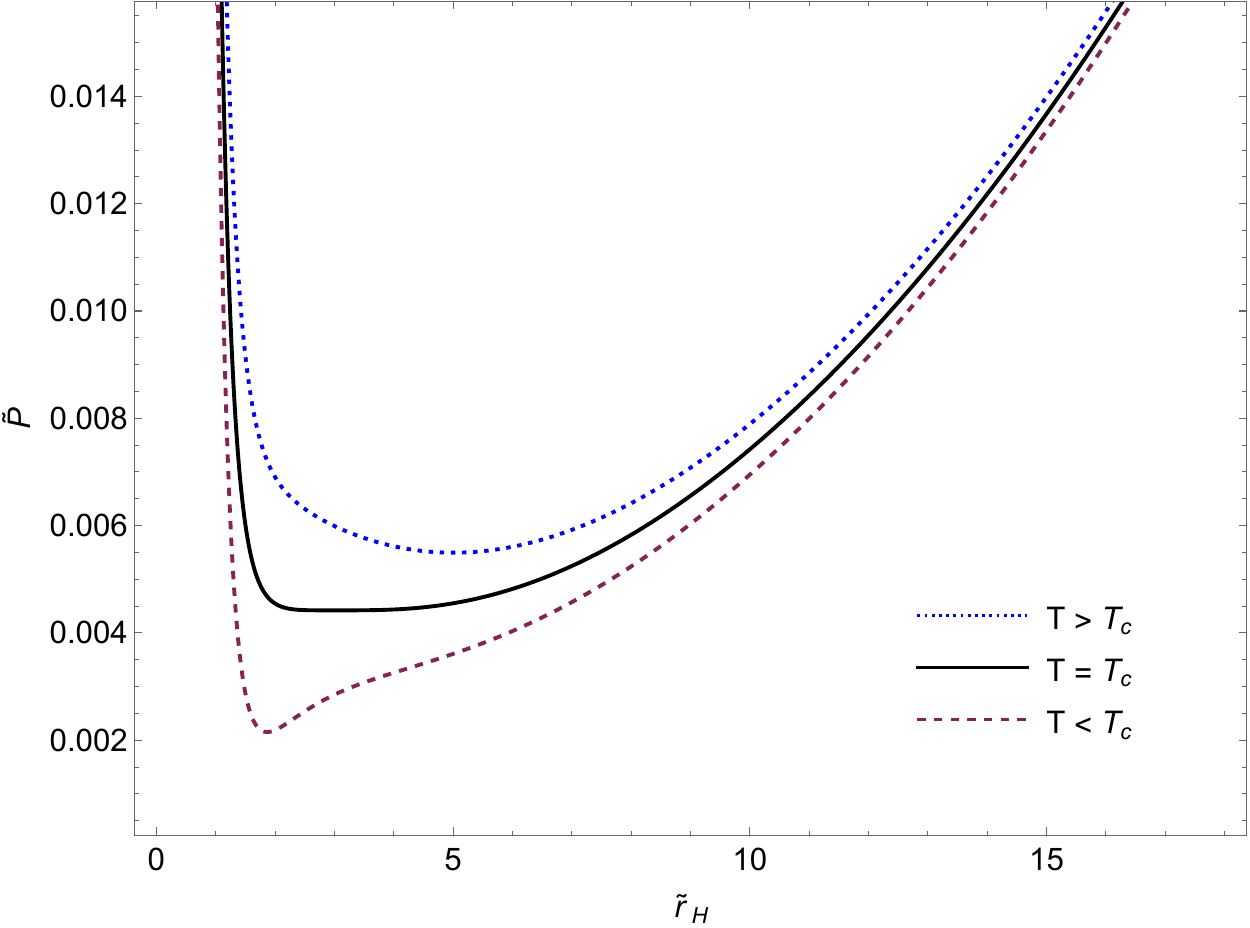}}
\subcaptionbox{$\tilde{\lambda}=-0.4$}{\includegraphics[width=0.3\textwidth]{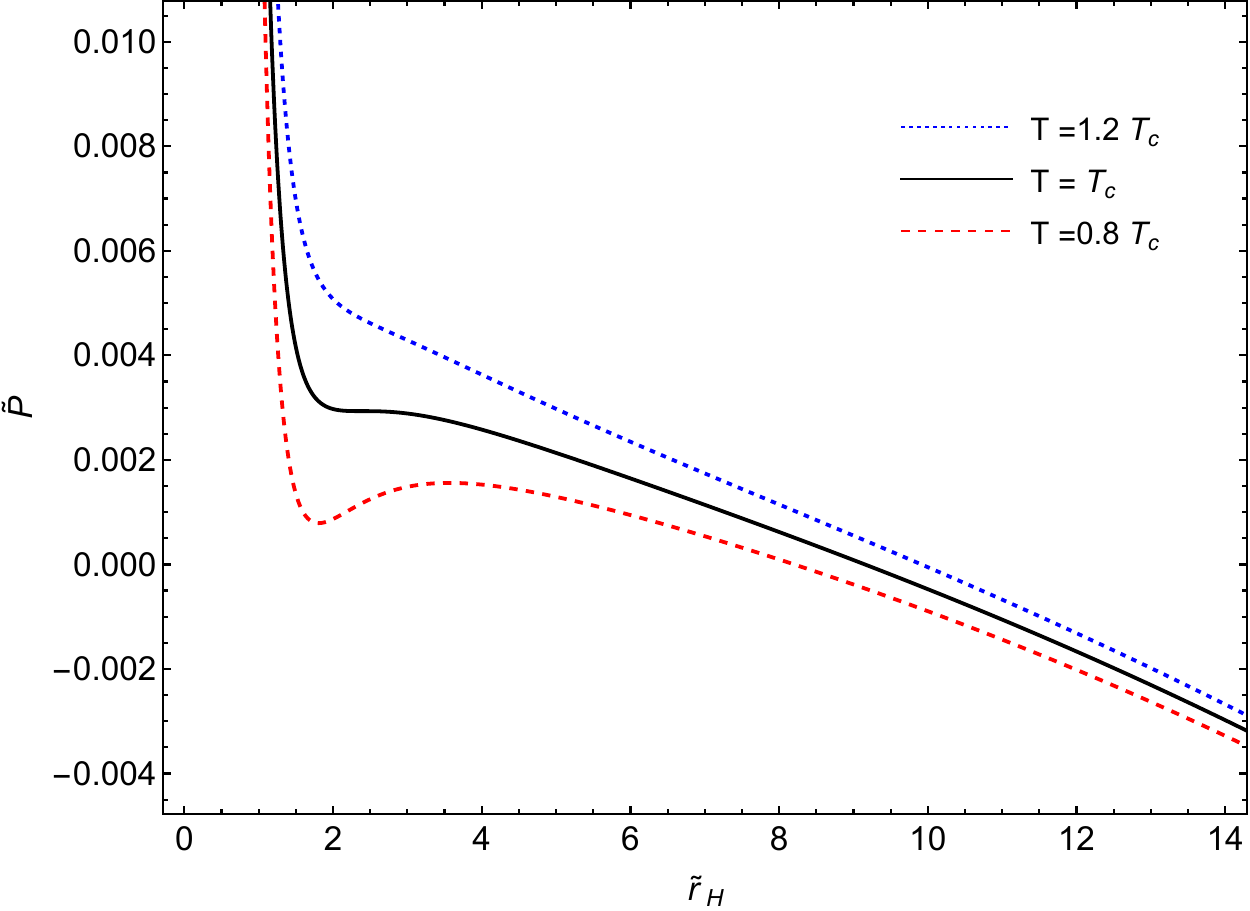}}
\subcaptionbox{$\tilde{\lambda}=-4$}{\includegraphics[width=0.3\textwidth]{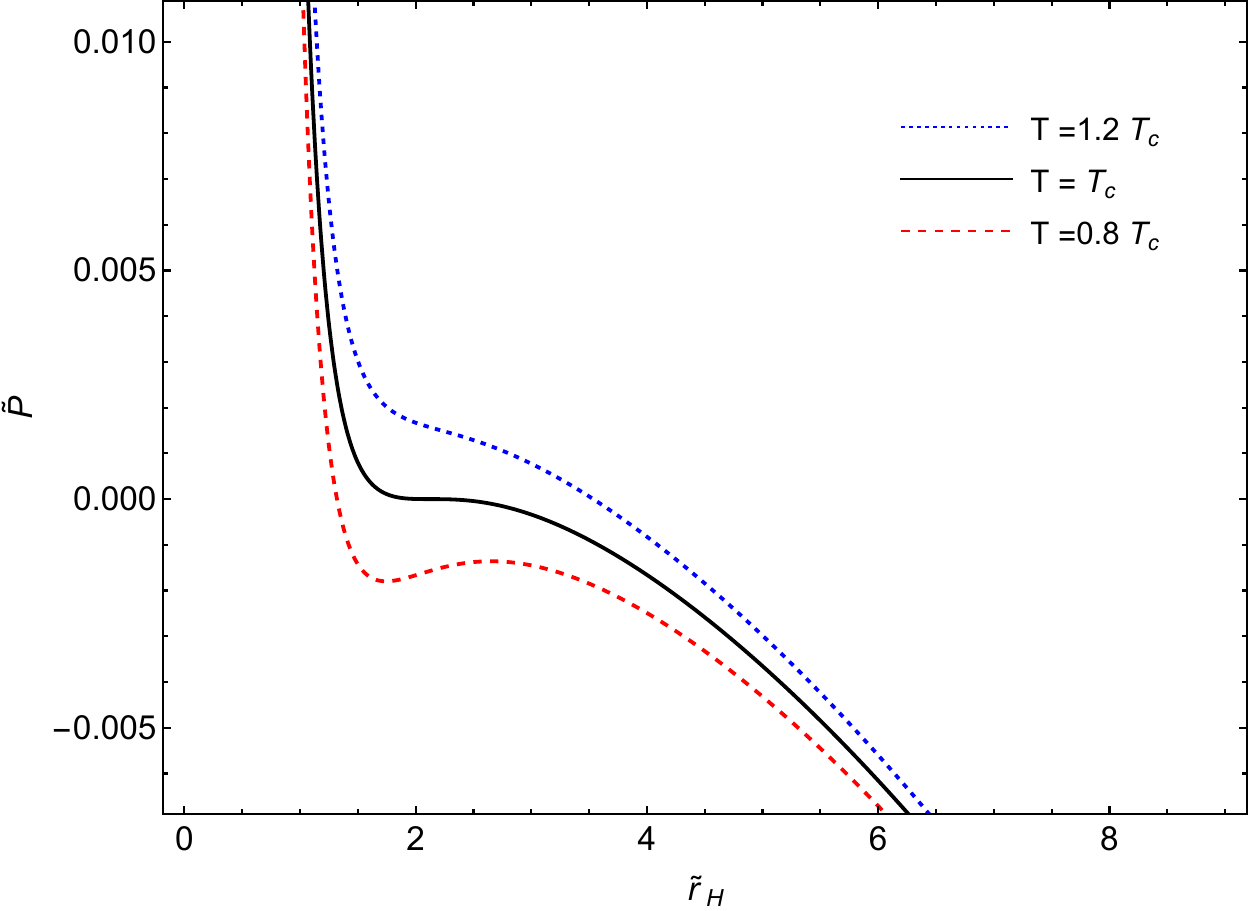}}
\caption{Pressure-radius isotherms for five representative values of the CKG parameter $\tilde{\lambda}$.}
\label{fig:3}
\end{figure*}

The branch structure of the critical temperature and radius determines how the extrema of the isotherms evolve. Figure~\ref{fig:3} shows the pressure-radius isotherms obtained from Eq.~\eqref{eq15} for five representative values of the CKG parameter. Figure~\ref{fig:3}(a) corresponds to the classical RN-AdS black hole. For $\tilde{T}<\tilde{T}_{c}$, the isotherms exhibit the characteristic van der Waals oscillatory behavior. The local maximum and minimum approach each other as the temperature increases and merge into a horizontal inflection point on the critical isotherm. A nonzero CKG parameter modifies the behavior of the isotherms at large radii. The correction term $\tilde{\lambda}\tilde{r}^{2}/(5832\pi)$ in the equation of state becomes dominant at sufficiently large radii, causing the isotherms to bend upward for positive CKG parameters and downward for negative ones. As shown in Fig.~\ref{fig:3}(b), for $\tilde{\lambda}=0.1$, the isotherms exhibit three extrema only within the temperature interval $\tilde{T}_{c,\rm large}<\tilde{T}<\tilde{T}_{c,\rm small}$, whereas only one minimum exists strictly below or above this interval. When $\tilde{\lambda}$ increases to unity, as shown in Fig.~\ref{fig:3}(c), the two critical temperatures coincide, and the temperature interval in which three distinct extrema coexist disappears. By contrast, the isotherms for negative CKG parameters in Fig.~\ref{fig:3}(d) retain oscillatory behavior similar to that of RN-AdS black holes, but the critical pressure decreases with increasing $|\tilde{\lambda}|$. At $\tilde{\lambda}=-4$, as shown in Fig.~\ref{fig:3}(e), the critical pressure vanishes, and both extrema of the subcritical isotherms lie in the negative-pressure region. These results show that positive and negative CKG parameters modify the conditions for the existence of van der Waals oscillations by restricting the temperature interval and the pressure range, respectively.

The nonmonotonic behavior of the isotherms indicates the possibility of coexistence between different black hole configurations. At fixed temperature, pressure, electric charge, and CKG parameter, the thermodynamic competition between these configurations can be examined by comparing their Gibbs free energies~\cite{Li:2022oup}. The dimensionless Gibbs free energy is defined as
\begin{align}
\label{eq21}
\tilde{G}=\tilde{M}-\tilde{T}\tilde{S},
\end{align}
where $\tilde{G}=G/Q$ and $\tilde{S}=S/Q^{2}$. Combining the expressions for the mass, temperature, and entropy in Eqs.~\eqref{eq8}-\eqref{eq10} with the dimensionless variables~\eqref{eq14}, we obtain
\begin{align}
\label{eq22}
\tilde{G}=\frac{\tilde{r}}{4}+\frac{3}{4\tilde{r}}-\frac{2\pi}{3}\tilde{P}\tilde{r}^{3}+\frac{\tilde{\lambda}\tilde{r}^{5}}{4860}.
\end{align}

\begin{figure*}[htbp]
\centering
\subcaptionbox{$\tilde{\lambda}=0$}{\includegraphics[width=0.36\textwidth]{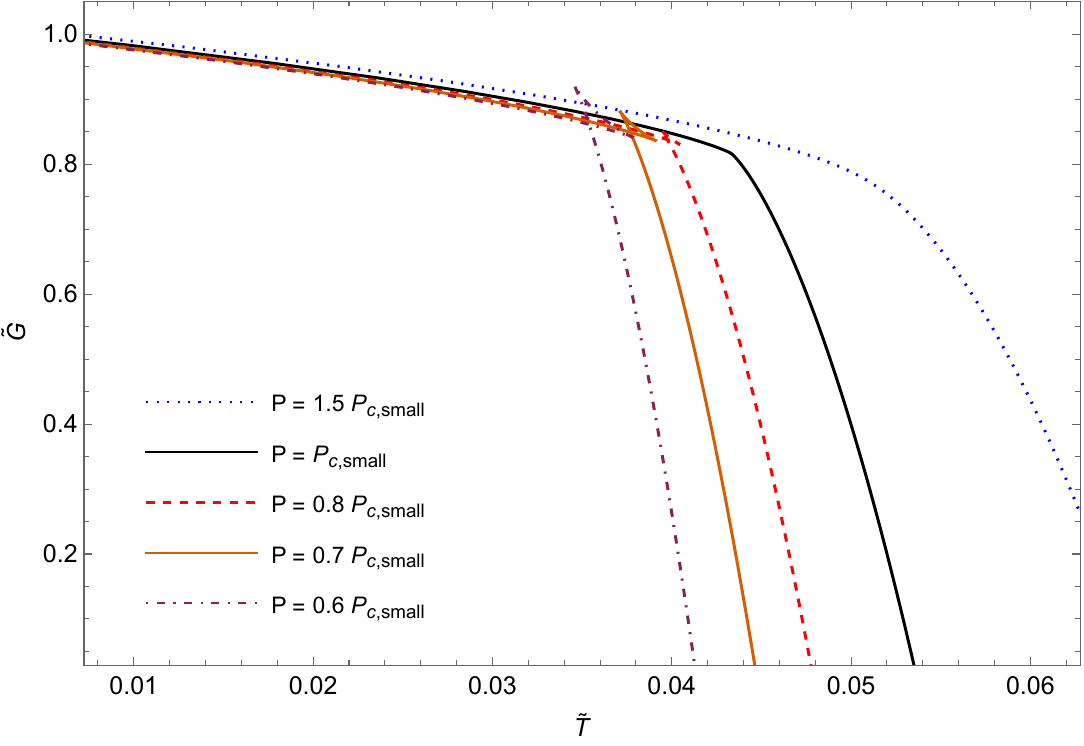}}
\subcaptionbox{$\tilde{\lambda}=0.1$}{\includegraphics[width=0.36\textwidth]{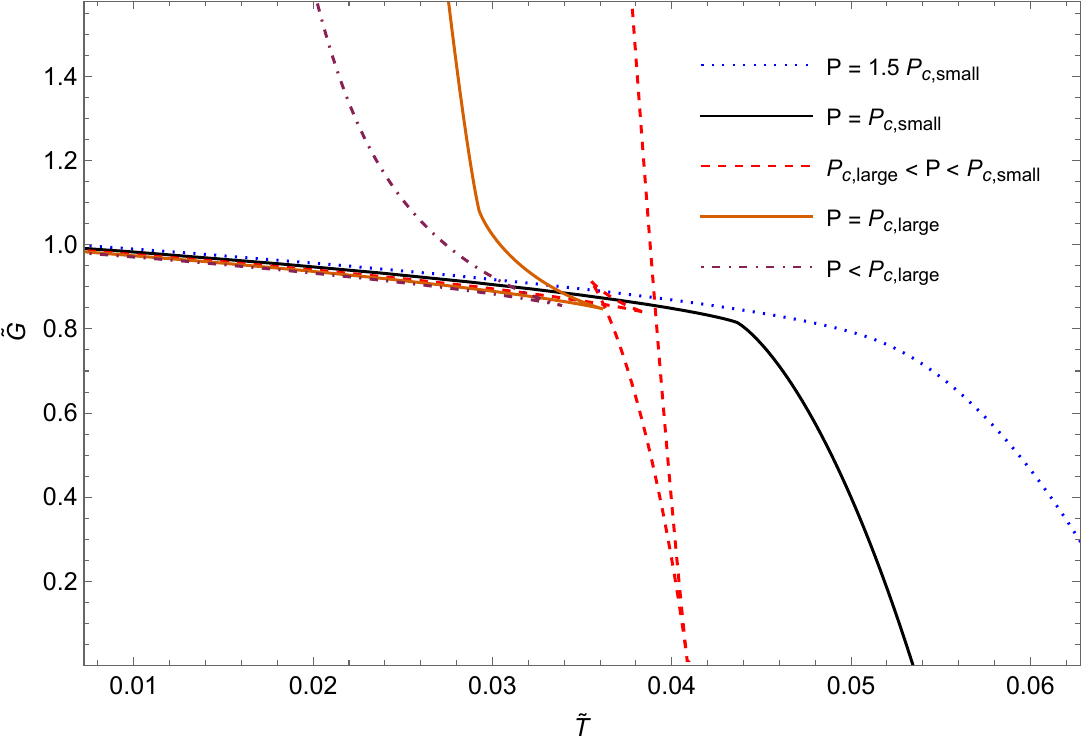}}
\subcaptionbox{$\tilde{\lambda}=0.1$}{\includegraphics[width=0.36\textwidth]{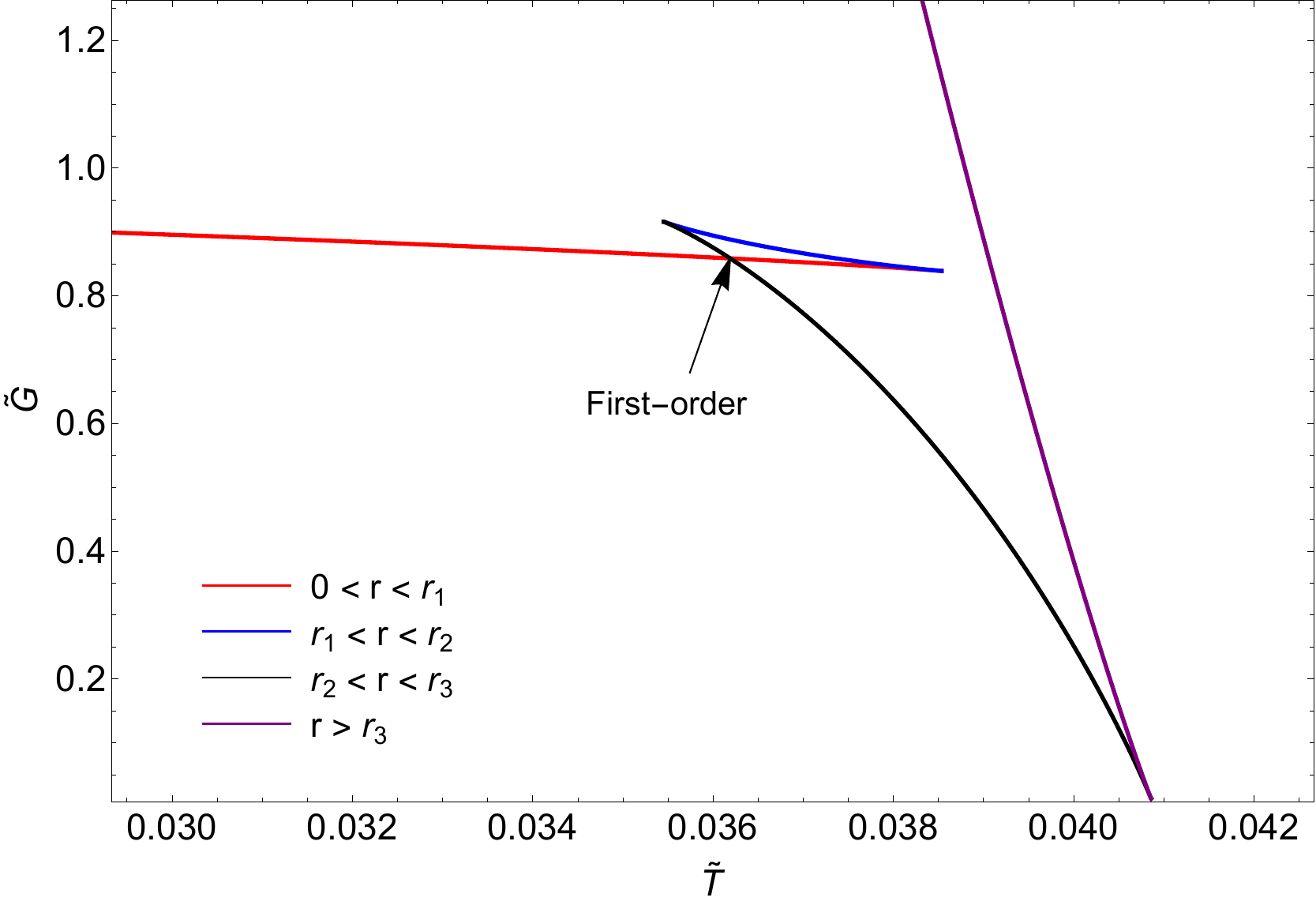}}
\subcaptionbox{$\tilde{\lambda}=-0.4$}{\includegraphics[width=0.36\textwidth]{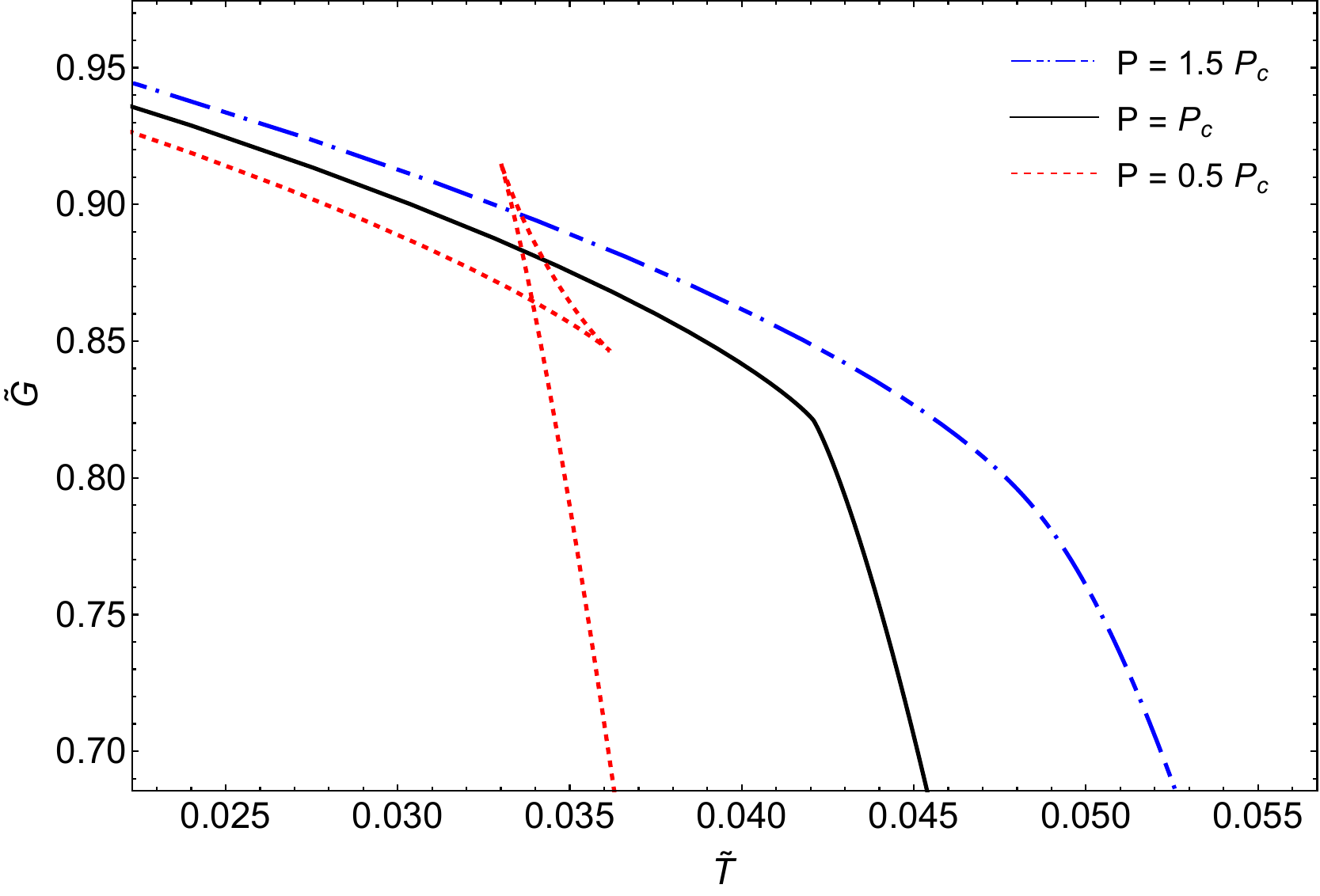}}
\caption{Gibbs free energy $\tilde{G}$ as a function of temperature $\tilde{T}$ for different values of the CKG parameter and pressure. (a) RN-AdS black holes with $\tilde{\lambda}=0$. (b) Charged black hole in CKG with $\tilde{\lambda}=0.1$. (c) Four thermodynamic branches of a representative swallowtail curve in panel (b), where the arrow indicates the first-order phase transition between small and large black holes. (d) Charged black hole in CKG with $\tilde{\lambda}=-0.4$.}
\label{fig:4}
\end{figure*}

Fig.~\ref{fig:4} shows the $\tilde{G}$-$\tilde{T}$ curves obtained from the Gibbs free energy~\eqref{eq22} and the Hawking temperature~\eqref{eq9} for different values of the CKG parameter and pressure. Figure~\ref{fig:4}(a) corresponds to the classical RN-AdS black hole. For $0<\tilde{P}<\tilde{P}_{c}$, the free energy exhibits the characteristic swallowtail behavior, with the intersection corresponding to a first-order phase transition between small and large black holes. As the pressure increases, the swallowtail shrinks and eventually disappears at the critical pressure. Figure~\ref{fig:4}(b) shows the free energy curves for $\tilde{\lambda}=0.1$. The CKG corrections to the free energy and temperature are proportional to $\tilde{\lambda}\tilde{r}^{5}$ and $-\tilde{\lambda}\tilde{r}^{3}$, respectively. For positive $\tilde{\lambda}$, these corrections cause the large-radius branch to turn back toward lower temperatures and higher free energies. For $\tilde{P}_{c,\rm large}<\tilde{P}<\tilde{P}_{c,\rm small}$, the Hawking temperature has three stationary points, which divide the free energy curve into four branches. Whether a swallowtail intersection exists within this pressure interval depends on whether the locally stable small and large black hole branches have equal Gibbs free energies at the same temperature. Figure~\ref{fig:4}(c) separately displays the curve exhibiting swallowtail behavior in Fig.~\ref{fig:4}(b). The three stationary points of the Hawking temperature, $\tilde{r}_{1}$, $\tilde{r}_{2}$, and $\tilde{r}_{3}$, divide the curve into four branches. The intersection of the red and black branches, indicated by the arrow, corresponds to two black hole configurations with the same temperature and Gibbs free energy and represents a first-order phase transition. Figure~\ref{fig:4}(d) shows the results for $\tilde{\lambda}=-0.4$. At subcritical pressures, the free energy curves retain the swallowtail structure characteristic of RN-AdS black holes, without the additional large-radius branch that turns back for positive CKG parameters.

The free energy curves reveal the existence of an additional large-radius branch, whose local thermodynamic stability can be examined using the heat capacity at constant pressure. At fixed electric charge and CKG parameter, the dimensionless heat capacity at constant pressure is defined as $\tilde{C}_{P}=\tilde{T}\left({\partial\tilde{S}}/{\partial\tilde{T}}\right)_{\tilde{P},\tilde{\lambda}}$, where $\tilde{C}_{P}=C_{P}/Q^{2}$. In the positive-temperature region, positive and negative heat capacities correspond to locally stable and unstable configurations with respect to thermal fluctuations, respectively, while divergences of the heat capacity occur at stationary points of the Hawking temperature. From Eqs.~\eqref{eq9}, \eqref{eq10}, and~\eqref{eq14}, we obtain
\begin{align}
\label{eq24}
\tilde{C}_{P}=\frac{2\pi\tilde{r}^{2}\left(8\pi\tilde{P}\tilde{r}^{4}+\tilde{r}^{2}-1-\frac{\tilde{\lambda}}{729}\tilde{r}^{6}\right)}{8\pi\tilde{P}\tilde{r}^{4}-\tilde{r}^{2}+3-\frac{3\tilde{\lambda}}{729}\tilde{r}^{6}}.
\end{align}

\begin{figure*}[htbp]
\centering
\subcaptionbox{$\tilde{\lambda}=0$}{\includegraphics[width=0.36\textwidth]{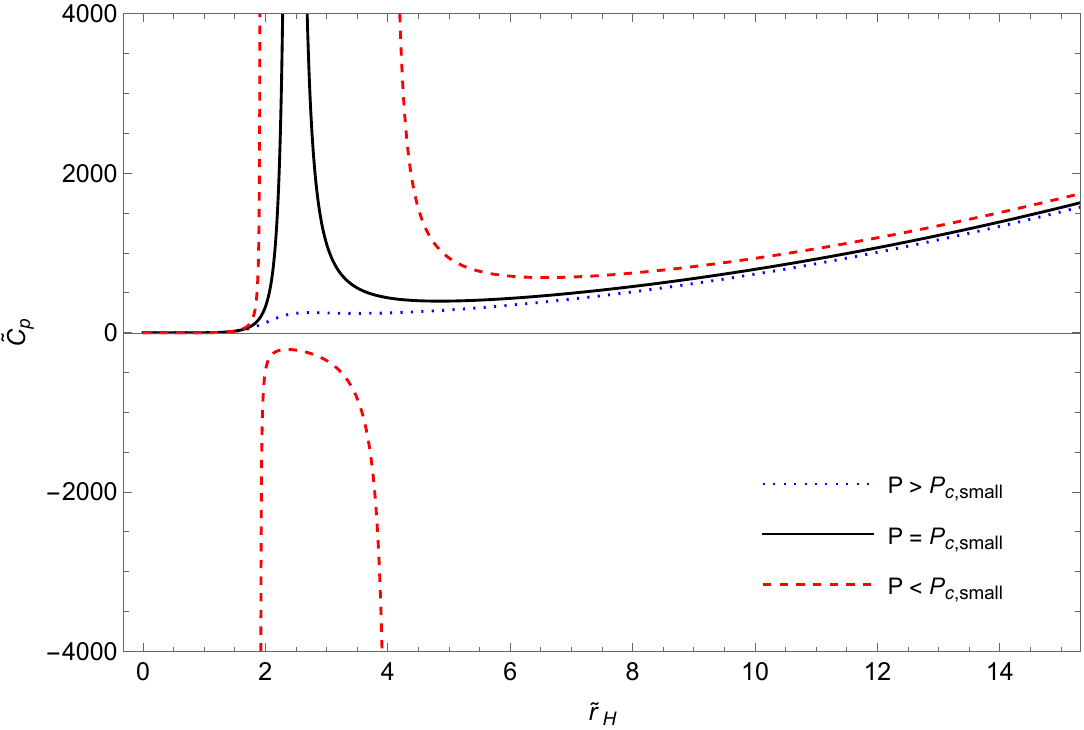}}
\subcaptionbox{$\tilde{\lambda}=-0.4$}{\includegraphics[width=0.36\textwidth]{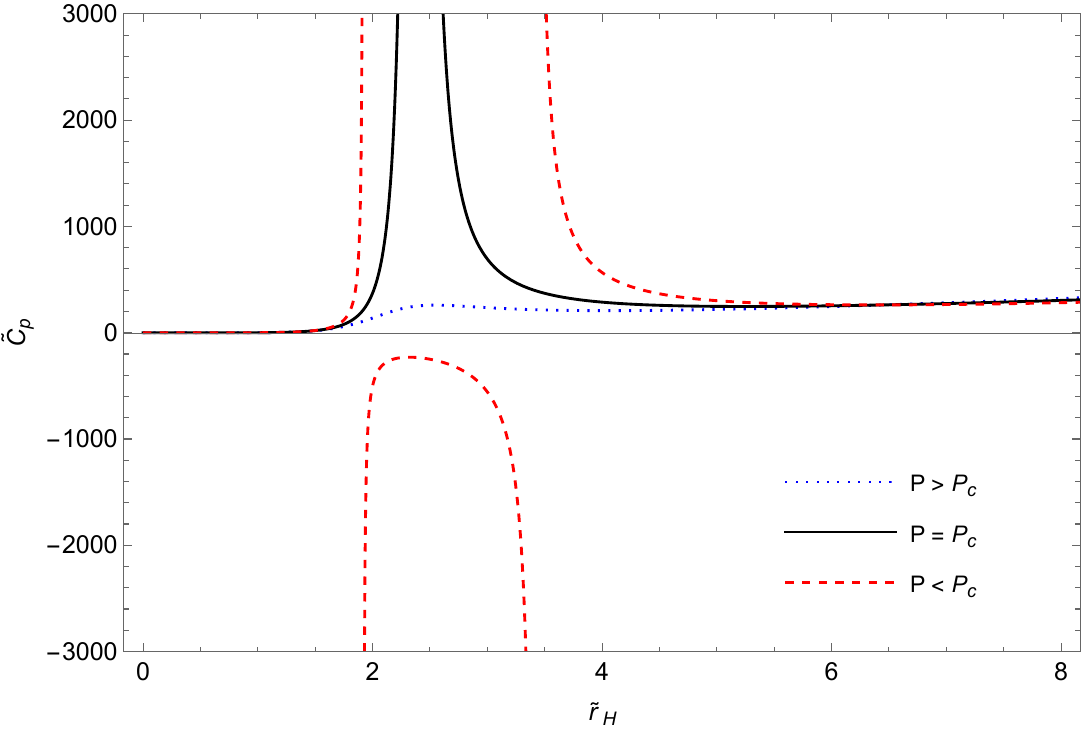}}
\subcaptionbox{$\tilde{\lambda}=0.1$}{\includegraphics[width=0.36\textwidth]{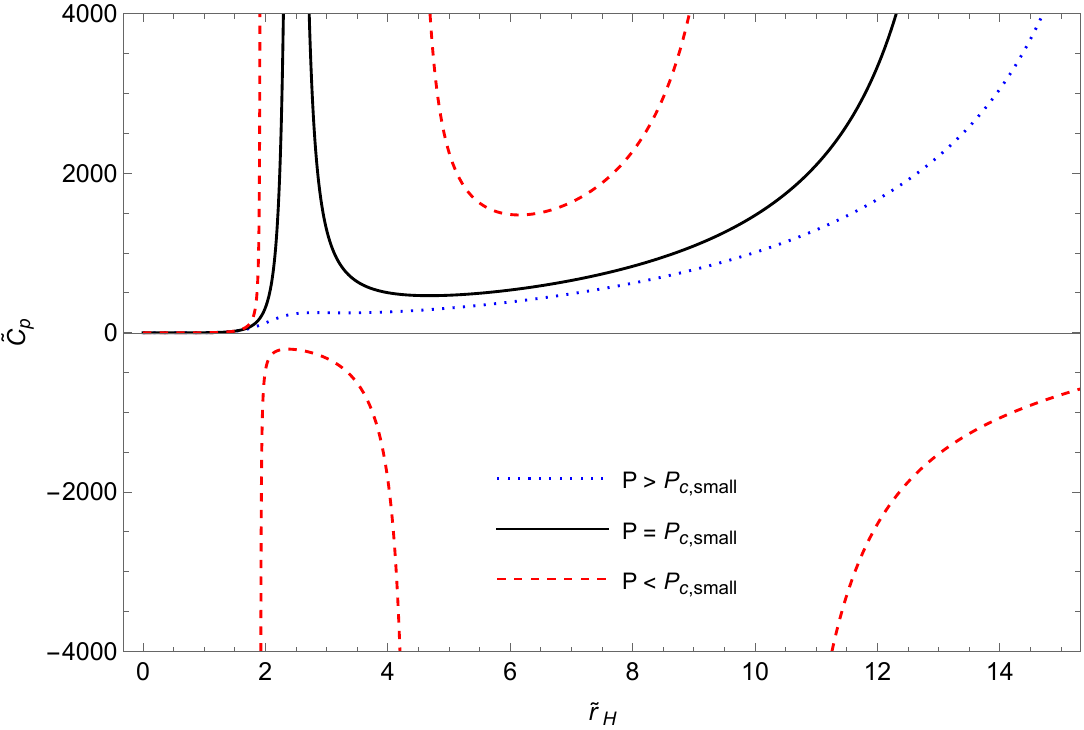}}
\subcaptionbox{$\tilde{\lambda}=0.1$}{\includegraphics[width=0.36\textwidth]{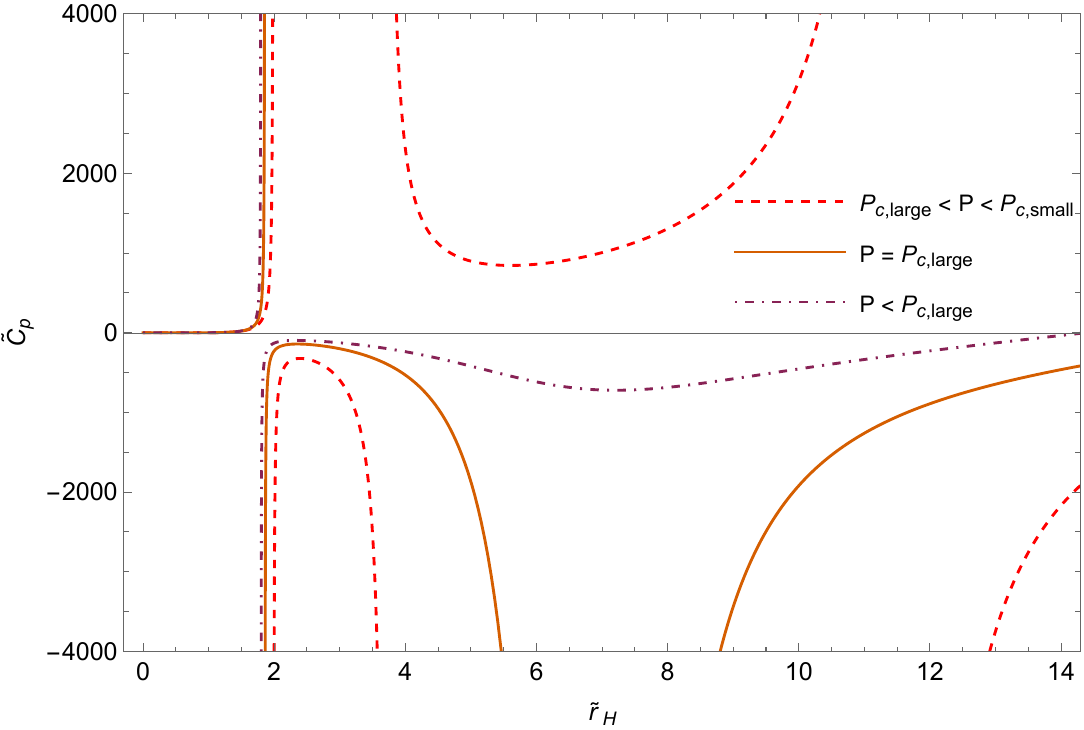}}
\caption{Heat capacity at constant pressure $\tilde{C}_{P}$ as a function of the horizon radius $\tilde{r}$ for different values of the CKG parameter and pressure. (a) RN-AdS black holes with $\tilde{\lambda}=0$. (b) Charged black hole in CKG with $\tilde{\lambda}=-0.4$. (c) and (d) Charged black hole in CKG with $\tilde{\lambda}=0.1$ at different pressures.}
\label{fig:6}
\end{figure*}

The heat capacity curves obtained from Eq.~\eqref{eq24} are shown in Fig.~\ref{fig:6}. Figure~\ref{fig:6}(a) corresponds to the classical RN-AdS black hole. For $\tilde{P}>\tilde{P}_{c}$, the heat capacity is positive throughout the positive-temperature region. At $\tilde{P}=\tilde{P}_{c}$, the heat capacity diverges at the critical radius without changing sign. For $0<\tilde{P}<\tilde{P}_{c}$, two divergences divide the curve into three branches corresponding to locally stable small black holes, unstable intermediate black holes, and locally stable large black holes. For $\tilde{\lambda}=-0.4$, the stability structure remains similar to that of the classical case (Fig.~\ref{fig:6}(b)). However, at fixed positive pressure, the asymptotic behavior of the heat capacity at large radii changes from $2\pi\tilde{r}^{2}$ to $2\pi\tilde{r}^{2}/3$, as follows from Eq.~\eqref{eq24}. By contrast, positive CKG parameters modify the stability structure of the black holes. Figures~\ref{fig:6}(c) and~\ref{fig:6}(d) show that, for $\tilde{\lambda}=0.1$ and $\tilde{P}_{c,\rm large}<\tilde{P}<\tilde{P}_{c,\rm small}$, three divergences divide the positive-temperature configurations into four branches, with the heat capacity successively taking positive, negative, positive, and negative values as the horizon radius increases. The positive CKG correction causes the Hawking temperature to decrease with increasing horizon radius in the large-radius regime, giving rise to the purple branch with negative heat capacity that turns upward in Fig.~\ref{fig:4}(c). Topological approaches based on the free energy can distinguish between locally stable and unstable black hole branches~\cite{Wei:2022dzw,Wei:2024gfz}, with the resulting classification depending on the spacetime configuration, thermodynamic ensemble, and temperature~\cite{Gogoi:2023xzy,Wu:2023meo,Wu:2024rmv}. The branch structure obtained here is similar to that found in the thermodynamic topological analysis of charged CKG black holes in Ref.~\cite{2506.03695}.

To clarify the nature of the two candidate critical points and determine whether CKG corrections modify the critical universality class, we examine the behavior of the equation of state near the critical points~\cite{Kubiznak:2012wp}. We introduce the reduced variables
\begin{align}
\label{eq25}
\phi=\frac{\tilde{r}-\tilde{r}_{c}}{\tilde{r}_{c}},\quad t=\frac{\tilde{T}-\tilde{T}_{c}}{\tilde{T}_{c}},\quad p=\frac{\tilde{P}-\tilde{P}_{c}}{\tilde{P}_{c}}.
\end{align}
Using the criticality conditions~\eqref{eq16}, we expand the equation of state~\eqref{eq15} around a critical point to obtain
\begin{align}
\label{eq26}
p=At+Bt\phi+C\phi^{3}+\mathcal{O}(t\phi^{2},\phi^{4}),
\end{align}
where, upon using Eq.~\eqref{eq17}, the expansion coefficients can be expressed as
\begin{align}
\label{eq27}
A=\frac{\tilde{T}_{c}}{2\tilde{r}_{c}\tilde{P}_{c}},\quad B=-A,\quad C=\frac{\tilde{r}_{c}^{2}-9}{6\pi\tilde{P}_{c}\tilde{r}_{c}^{4}}.
\end{align}
For the small-radius critical branch, $\tilde{r}_{c}<3$, and hence $B<0$ and $C<0$. The critical isotherm has a negative slope in the vicinity of the critical point, corresponding to a positive isothermal compressibility, consistent with conventional van der Waals critical behavior. In contrast, the large-radius candidate critical branch satisfies $\tilde{r}_{c}>3$ and $C>0$. The critical isotherm has a positive slope in the vicinity of the critical point, corresponding to a negative isothermal compressibility. Together with the preceding analysis of the heat capacity, these results indicate that the small-radius critical point corresponds to the critical endpoint of the conventional small/large black hole phase transition, whereas the large-radius candidate critical point determines the lower pressure bound for the existence of the locally stable large black hole branch. Thus, the two candidate critical branches differ not only in their critical temperatures and pressures but also in their local thermodynamic stability.

As the dimensionless CKG parameter increases, the two candidate critical branches approach each other, and their cubic coefficients $C$ approach zero from negative and positive values, respectively. Meanwhile, the pressure interval in which the two locally stable branches coexist becomes narrower. At $\tilde{\lambda}=1$, the two candidate critical branches merge at $\tilde{r}_{c}=3$, where the cubic coefficient $C$ vanishes and higher-order terms in the expansion of the equation of state must be considered. The leading nonvanishing term on the critical isotherm is given by
\begin{align}
p=\frac{2}{3}\phi^4+\mathcal{O}(\phi^5).
\end{align}
Thus, as the two candidate critical branches merge, the horizontal inflection point governed by the cubic term is replaced by a minimum governed by the quartic term. This change in the local behavior of the equation of state is also reflected in the thermodynamic stability of the black holes. At $\tilde{\lambda}=1$, the second derivative of the Hawking temperature with respect to the horizon radius satisfies
\begin{align}
\left(\frac{\partial^2\tilde{T}}{\partial\tilde{r}^2}\right)_{\tilde{P}}=-\frac{(\tilde{r}^2-9)^2(\tilde{r}^2+18)}{486\pi\tilde{r}^5}\leq0.
\end{align}
This implies that, at any given pressure, the Hawking temperature has at most one stationary point, and two distinct locally stable branches can no longer coexist. Therefore, the merger of the two candidate critical branches not only modifies the local behavior of the critical isotherm but also eliminates the stability structure required for conventional small/large black hole phase coexistence. In what follows, we restrict our analysis of the critical exponents to the conventional critical points associated with the small/large black hole phase transition.

Since both the entropy and the thermodynamic volume depend only on the horizon radius, the entropy is independent of temperature at fixed volume. The heat capacity at constant volume therefore vanishes,
\begin{align}
\label{eq28}
\tilde{C}_{V}=\tilde{T}\left(\frac{\partial\tilde{S}}{\partial\tilde{T}}\right)_{\tilde{V},\tilde{\lambda}}=0,
\end{align}
where $\tilde{V}=V/Q^{3}$ and $\tilde{C}_{V}=C_{V}/Q^{2}$. According to the definition of the critical exponent through the scaling relation $\tilde{C}_{V}\sim|t|^{-\alpha}$, the absence of a singularity in the heat capacity corresponds to $\alpha=0$.

The critical exponent $\beta$ characterizes the scaling behavior of the order parameter. For small and large black holes in phase equilibrium near the critical point, let $p_*$ denote the reduced coexistence pressure, and let $\phi_s$ and $\phi_l$ denote the reduced deviations of the horizon radii of the two phases from the critical radius. The two phases satisfy the condition of equal pressure, $p(\phi_s,t)=p(\phi_l,t)=p_*$, together with Maxwell's equal-area law in the $\tilde{P}$-$\tilde{V}$ plane, $\int_{\tilde{V}_s}^{\tilde{V}_l}(\tilde{P}-\tilde{P}_*){\rm d}\tilde{V}=0$, where $\tilde{P}_*=\tilde{P}_c(1+p_*)$. Since ${\rm d}\tilde{V}=3\tilde{V}_{c}(1+\phi)^2{\rm d}\phi$, combining the equal-pressure condition with Maxwell's equal-area law to leading nonvanishing order yields
\begin{align}
\label{eq29}
\phi_l\simeq-\phi_s\simeq\sqrt{-\frac{Bt}{C}},\quad t<0.
\end{align}
Taking the difference between the horizon radii of the two phases as the order parameter, we obtain
\begin{align}
\label{eq30}
\Delta\tilde{r}=\tilde{r}_{l}-\tilde{r}_{s}\simeq2\tilde{r}_{c}\sqrt{-\frac{Bt}{C}}\propto(-t)^{1/2},
\end{align}
which gives $\beta=1/2$.

The dimensionless isothermal compressibility is defined as
\begin{align}
\label{eq31}
\tilde{\kappa}_{T}=-\frac{1}{\tilde{V}}\left(\frac{\partial\tilde{V}}{\partial\tilde{P}}\right)_{\tilde{T},Q,\tilde{\lambda}}=-\frac{3}{\tilde{r}}\left[\left(\frac{\partial\tilde{P}}{\partial\tilde{r}}\right)_{\tilde{T},Q,\tilde{\lambda}}\right]^{-1}.
\end{align}
From Eq.~\eqref{eq26}, as the critical point is approached from above the critical temperature along the critical isochore $\phi=0$, the isothermal compressibility behaves as
\begin{align}
\label{eq32}
\tilde{\kappa}_{T}=-\frac{3}{\tilde{P}_{c}Bt}\propto t^{-1},
\end{align}
which gives $\gamma=1$. Along the critical isotherm $t=0$, Eq.~\eqref{eq26} reduces to
\begin{align}
\label{eq33}
p=C\phi^{3}+\mathcal{O}(\phi^{4}),
\end{align}
implying $|p|\propto|\phi|^{3}$ and hence $\delta=3$.

The four critical exponents associated with the conventional small/large black hole phase transition are therefore
\begin{align}
\label{eq34}
\alpha=0,\quad \beta=\frac{1}{2},\quad \gamma=1,\quad \delta=3.
\end{align}
These exponents coincide with those of RN-AdS black holes and van der Waals fluids~\cite{Kubiznak:2012wp}. Thus, although CKG corrections modify the number of candidate critical points, the asymptotic behavior of the isotherms, and the local thermodynamic stability of black holes, the conventional critical points remain in the mean-field universality class.

\section{Joule-Thomson expansion of a charged black hole in conformal Killing gravity}
\label{sec4}

The analysis in Sec.~\ref{sec3} shows that candidate critical points satisfying the conditions of positive temperature and pressure exist only in the parameter range $-4<\tilde{\lambda}\leq1$. Unlike equilibrium phase transitions, Joule-Thomson expansion describes the temperature variation of a system during an isenthalpic decrease in pressure, and its analysis does not rely on the existence of critical points~\cite{Okcu:2016tgt}. Therefore, in this section, we consider a wider range of the CKG parameter to investigate the effects of gravitational corrections on the cooling and heating behavior of black holes.

At fixed electric charge and CKG parameter, the dimensionless Joule-Thomson coefficient is defined as
\begin{align}
\label{eq35}
\tilde{\mu}=\frac{\mu}{Q}=\left(\frac{\partial\tilde{T}}{\partial\tilde{P}}\right)_{\tilde{M},\tilde{\lambda}}.
\end{align}
Since the pressure decreases during expansion, $\tilde{\mu}>0$ and $\tilde{\mu}<0$ correspond to cooling and heating, respectively, while $\tilde{\mu}=0$ defines the inversion condition separating these two regimes. According to the extended first law of black hole thermodynamics~\eqref{eq11}, the relation $\tilde{T}{\rm d}\tilde{S}+\tilde{V}{\rm d}\tilde{P}=0$ holds at fixed mass, electric charge, and CKG parameter. Using the expressions for the entropy and thermodynamic volume in Eqs.~\eqref{eq10} and~\eqref{eq12}, we obtain $\left({\partial\tilde{r}}/{\partial\tilde{P}}\right)_{\tilde{M},\tilde{\lambda}}=-{2\tilde{r}^{2}}/{3\tilde{T}}$. Applying the chain rule to the Hawking temperature~\eqref{eq9}, the Joule-Thomson coefficient can be expressed as
\begin{align}
\label{eq37}
\tilde{\mu}&=\left(\frac{\partial\tilde{T}}{\partial\tilde{P}}\right)_{\tilde{r},\tilde{\lambda}}+\left(\frac{\partial\tilde{T}}{\partial\tilde{r}}\right)_{\tilde{P},\tilde{\lambda}}\left(\frac{\partial\tilde{r}}{\partial\tilde{P}}\right)_{\tilde{M},\tilde{\lambda}}
\nonumber\\
&=2\tilde{r}-\frac{2\tilde{r}^{2}}{3\tilde{T}}\left(\frac{\partial\tilde{T}}{\partial\tilde{r}}\right)_{\tilde{P},\tilde{\lambda}} =\frac{8\tilde{r}^{2}}{3\tilde{T}}\left(\tilde{P}-\frac{3-2\tilde{r}^{2}}{8\pi\tilde{r}^{4}}\right).
\end{align}
Setting $\tilde{\mu}=0$ and using the equation of state~\eqref{eq15}, we obtain the parametric expressions for the inversion pressure and temperature,
\begin{align}
\label{eq38}
\tilde{P}_{i}=\frac{3-2\tilde{r}_{i}^{2}}{8\pi\tilde{r}_{i}^{4}},
\quad
\tilde{T}_{i}=\frac{1}{4\pi\tilde{r}_{i}}\left(\frac{2}{\tilde{r}_{i}^{2}}-1-\frac{\tilde{\lambda}\tilde{r}_{i}^{4}}{729}\right),
\end{align}
where $\tilde{r}_{i}$ denotes the inversion radius. Note that the CKG parameter does not appear explicitly in the expression for the inversion pressure but affects the inversion temperature through a correction term proportional to $-\tilde{\lambda}\tilde{r}_{i}^{3}$. Consequently, at a given inversion pressure, positive values of the CKG parameter lower the inversion temperature, whereas negative values raise it.

\begin{figure*}[htbp]
\centering
\subcaptionbox{$\tilde{\lambda}\geq0$}{\includegraphics[width=0.36\textwidth]{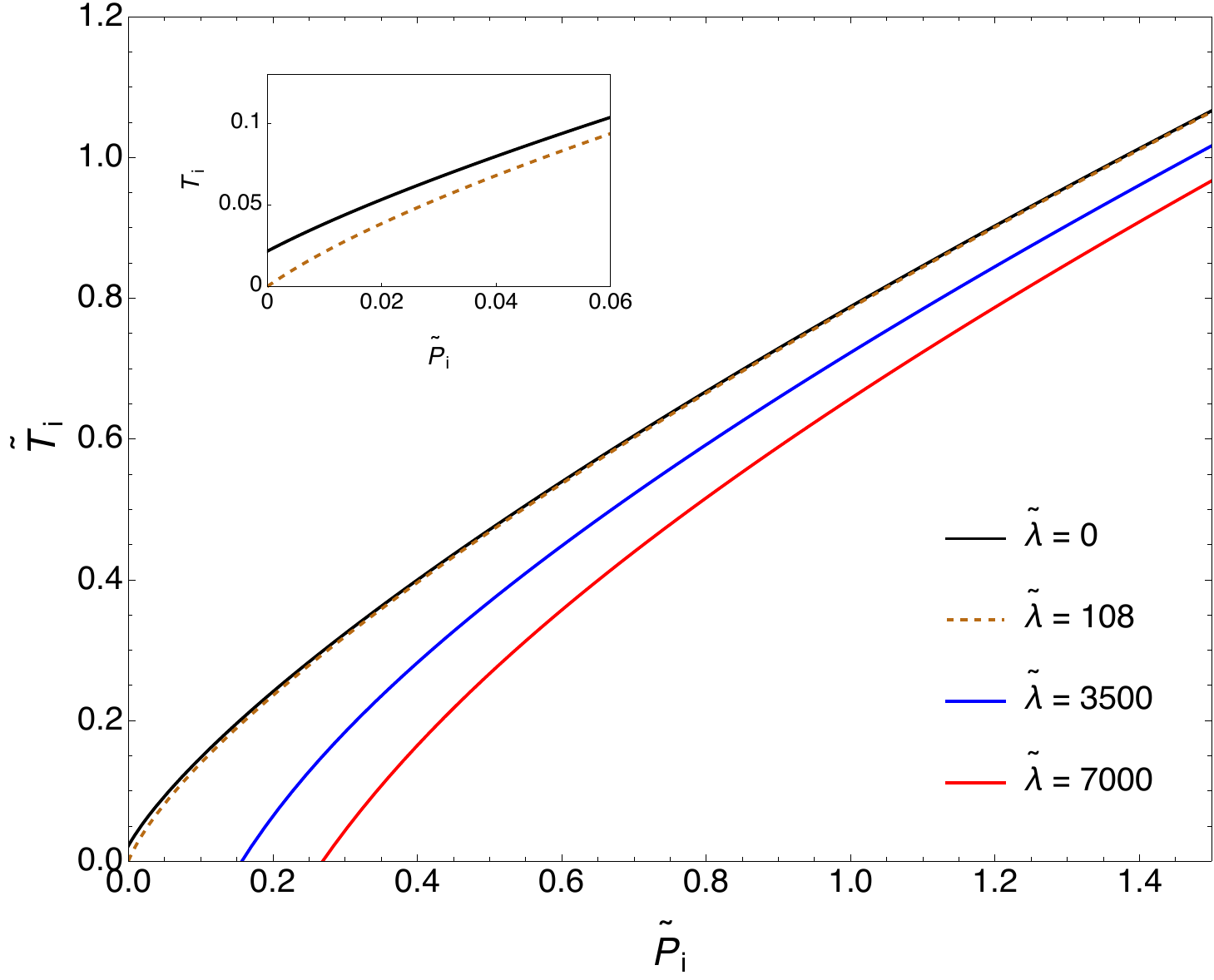}}
\subcaptionbox{$\tilde{\lambda}\leq0$}{\includegraphics[width=0.36\textwidth]{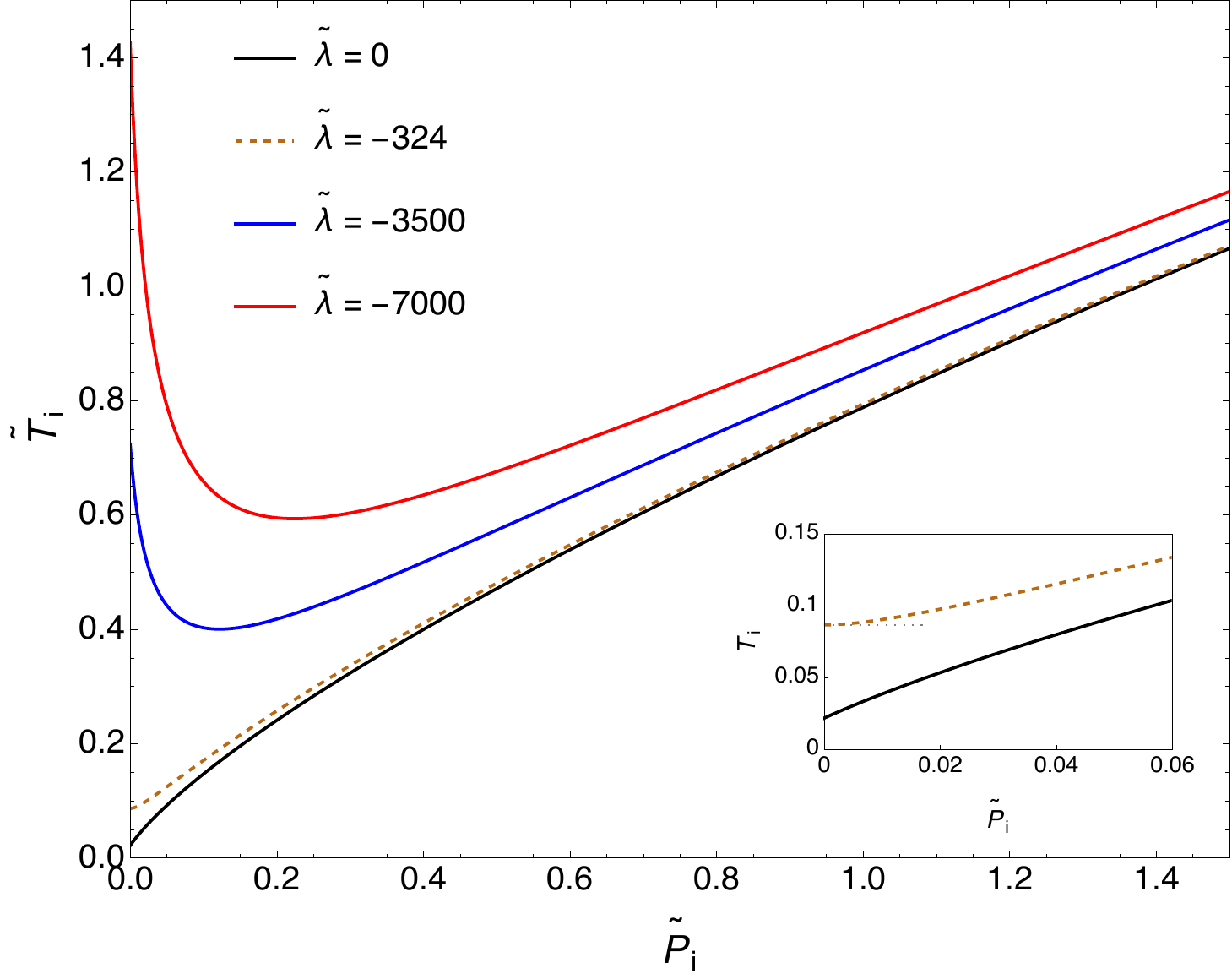}}
\caption{Inversion temperature $\tilde{T}_{i}$ as a function of inversion pressure $\tilde{P}_{i}$ for different values of the CKG parameter. (a) $\tilde{\lambda}\geq0$. (b) $\tilde{\lambda}\leq0$.}
\label{fig:7}
\end{figure*}

The inversion curves obtained from Eq.~\eqref{eq38} are shown in Fig.~\ref{fig:7}. For the classical RN-AdS black hole (black solid curve), the inversion temperature increases monotonically with the inversion pressure and attains its minimum value $\tilde{T}_{i}^{\rm min}=1/(6\sqrt{6}\pi)$ in the limit of vanishing pressure. The ratio of the minimum inversion temperature to the critical temperature is $\tilde{T}_{i}^{\rm min}/\tilde{T}_{c}=1/2$, in agreement with the result of Ref.~\cite{Okcu:2016tgt}. As shown in Fig.~\ref{fig:7}(a), the inversion curves shift toward lower temperatures as the positive CKG parameter increases. In the limit of vanishing inversion pressure, the inversion radius is $\tilde{r}_{i}=\sqrt{3/2}$, and the corresponding inversion temperature is
\begin{align}
\label{eq39}
\left.\tilde{T}_{i}\right|_{\tilde{P}_{i}=0}
=\frac{1}{6\sqrt{6}\pi}\left(1-\frac{\tilde{\lambda}}{108}\right).
\end{align}
The above expression yields a threshold value of $\tilde{\lambda}_{c,+}=108$ (brown dashed curve). For $\tilde{\lambda}>\tilde{\lambda}_{c,+}$, the inversion temperature at zero pressure becomes negative, and the positive-temperature portion of the inversion curve exists only above a nonzero pressure threshold. By contrast, negative CKG parameters shift the inversion curves toward higher temperatures and can change their monotonic behavior, as shown in Fig.~\ref{fig:7}(b). Differentiating the inversion temperature in Eq.~\eqref{eq38} with respect to the inversion radius yields
\begin{align}
\label{eq40}
\frac{{\rm d}\tilde{T}_{i}}{{\rm d}\tilde{r}_{i}}=\frac{1}{4\pi}\left(-\frac{6}{\tilde{r}_{i}^{4}}+\frac{1}{\tilde{r}_{i}^{2}}-\frac{\tilde{\lambda}\tilde{r}_{i}^{2}}{243}\right).
\end{align}
Combining this result with the positive-pressure condition $0<\tilde{r}_{i}<\sqrt{3/2}$, we obtain another threshold value, $\tilde{\lambda}_{c,-}=-324$ (brown dashed curve). For $\tilde{\lambda}<\tilde{\lambda}_{c,-}$, the inversion curve exhibits a minimum at a finite positive pressure, and the inversion temperature initially decreases and subsequently increases with increasing inversion pressure. This nonmonotonic behavior is absent in the inversion curve of the classical RN-AdS black hole and allows for the possibility of multiple inversion points along a single isenthalpic curve.

The inversion curve determines the conditions for the transition between cooling and heating, whereas the temperature variation during expansion depends on the isenthalpic path of the black hole. At fixed $\tilde{M}$ and $\tilde{\lambda}$, the mass expression~\eqref{eq8} and the Hawking temperature~\eqref{eq9} yield
\begin{align}
\label{eq41}
\tilde{P}(\tilde{r})&=\frac{3\left(10\tilde{M}\tilde{r}-5\tilde{r}^{2}-5+\frac{\tilde{\lambda}}{729}\tilde{r}^{6}\right)}{40\pi\tilde{r}^{4}},
\nonumber\\
\tilde{T}(\tilde{r})&=\frac{15\tilde{M}\tilde{r}-5\tilde{r}^{2}-10-\frac{\tilde{\lambda}}{729}\tilde{r}^{6}}{10\pi\tilde{r}^{3}}.
\end{align}
These expressions determine the isenthalpic curves in the $\tilde{P}$-$\tilde{T}$ plane, with the horizon radius as a parameter. From $\left({\partial\tilde{r}}/{\partial\tilde{P}}\right)_{\tilde{M},\tilde{\lambda}}$, it follows that, in the positive-temperature region, the pressure decreases monotonically with increasing horizon radius along an isenthalpic curve. Thus, the direction from high to low pressure along the curve corresponds to the expansion of the black hole.

\begin{figure*}[htbp]
\centering
\subcaptionbox{}{\includegraphics[width=0.36\textwidth]{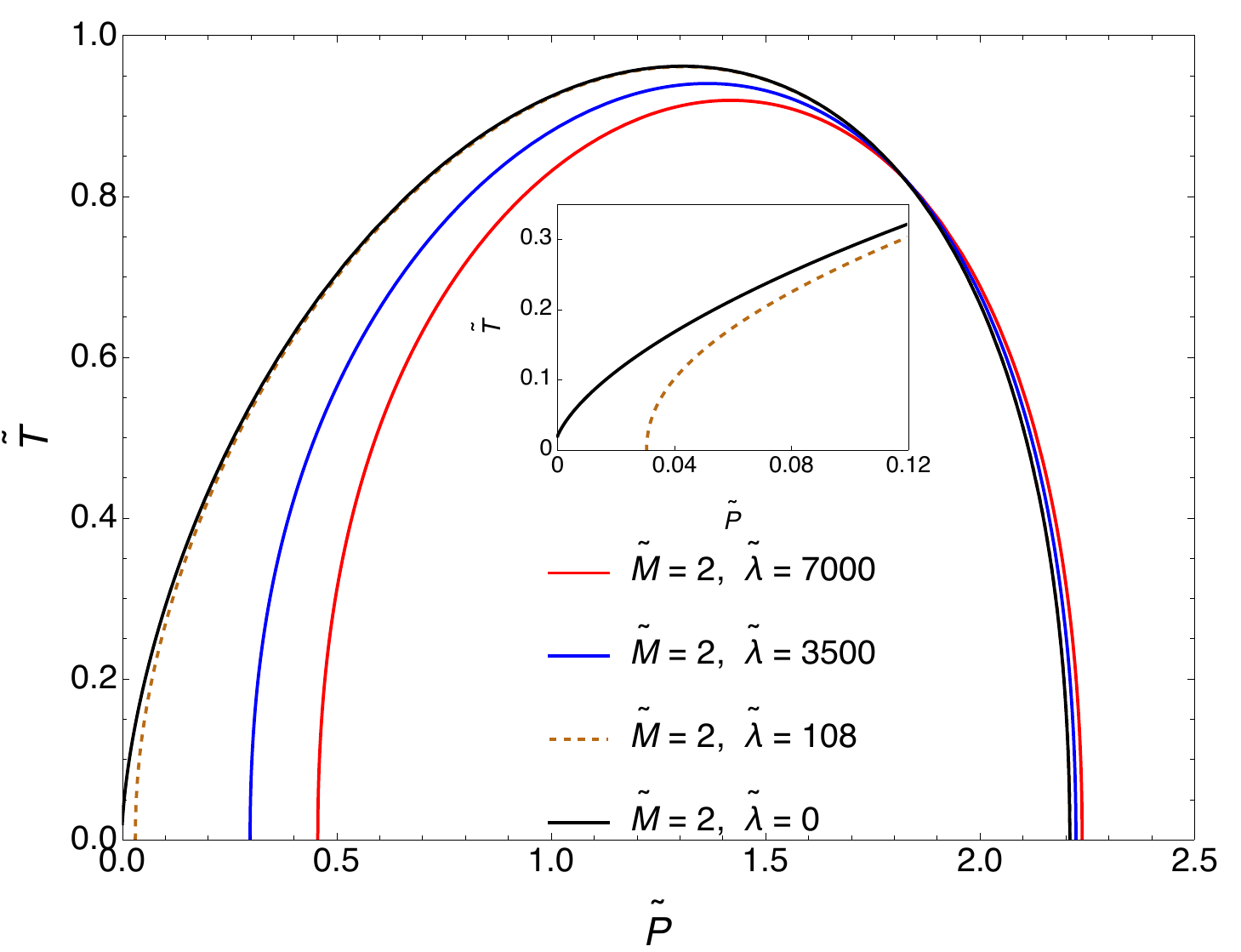}}
\subcaptionbox{}{\includegraphics[width=0.36\textwidth]{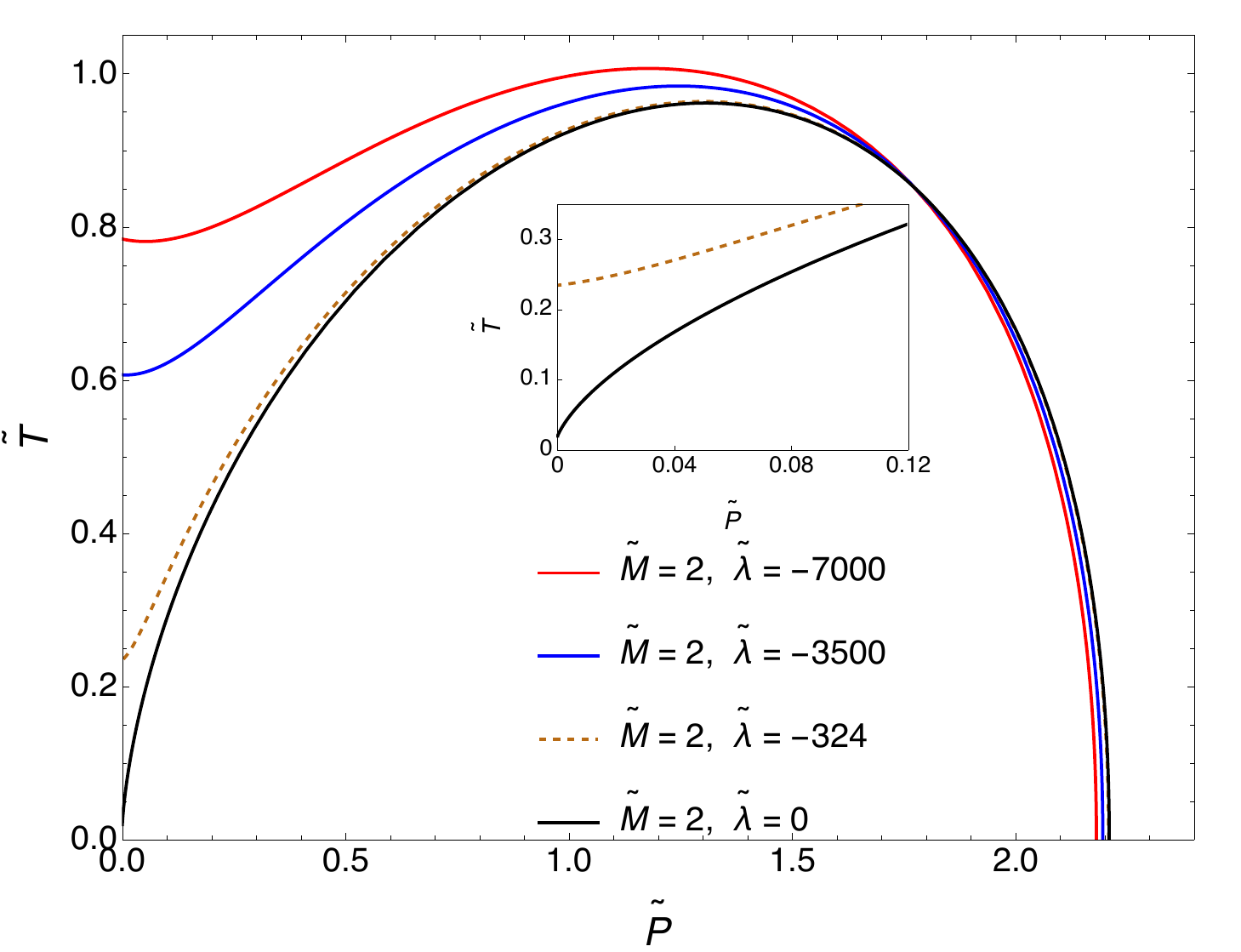}}
\caption{Isenthalpic curves for different values of the CKG parameter at fixed mass $\tilde{M}=2$. (a) $\tilde{\lambda}\geq0$. (b) $\tilde{\lambda}\leq0$. The insets show enlarged views of the low-pressure regions for the respective threshold values and the RN-AdS case.}
\label{fig:8}
\end{figure*}

Figure~\ref{fig:8} shows the isenthalpic curves obtained from Eq.~\eqref{eq41} for different values of the CKG parameter at fixed mass $\tilde{M}=2$, where the brown dashed curves correspond to the previously obtained inversion-curve thresholds $\tilde{\lambda}_{c,+}=108$ and $\tilde{\lambda}_{c,-}=-324$. In the high-pressure region, the isenthalpic curves for different CKG parameters are close to each other, whereas their differences become increasingly pronounced as the pressure decreases. This behavior can be understood from Eq.~\eqref{eq41}, in which the CKG corrections to the pressure and temperature are proportional to $\tilde{\lambda}\tilde{r}^{2}$ and $-\tilde{\lambda}\tilde{r}^{3}$, respectively. As the horizon radius increases during isenthalpic expansion, the contributions of these corrections become more significant. For the classical RN-AdS black hole, the temperature initially increases and subsequently decreases as the pressure decreases along an isenthalpic curve, with the transition from heating to cooling occurring at the inversion point. As shown in Fig.~\ref{fig:8}(a), increasing the positive CKG parameter lowers the maximum temperature of the isenthalpic curve and increases the corresponding inversion pressure, while shifting its low-pressure endpoint toward higher pressures. The inset shows that even at $\tilde{\lambda}=108$, the isenthalpic curve deviates considerably from the classical RN-AdS case in the low-pressure region and reaches zero temperature at $\tilde{P}\simeq0.0305$. As $\tilde{\lambda}$ increases further, the pressure range over which isenthalpic expansion occurs at positive temperatures becomes narrower. By contrast, negative CKG parameters increase the maximum temperature and decrease the corresponding inversion pressure, as shown in Fig.~\ref{fig:8}(b). More pronounced differences arise in the low-pressure region. For $\tilde{\lambda}=-324$, the black hole temperature approaches approximately $0.235$ in the limit of vanishing pressure, which is considerably higher than that of the RN-AdS black hole. As the magnitude of the negative CKG parameter increases, the cooling behavior in the low-pressure region becomes progressively weaker, and a distinct local minimum in temperature emerges at $\tilde{\lambda}=-7000$. Beyond this minimum, the temperature increases again as the pressure continues to decrease, indicating a transition from cooling back to heating during isenthalpic expansion.

\begin{figure*}[htbp]
\centering
\subcaptionbox{$\tilde{\lambda}=1000$}{\includegraphics[width=0.36\textwidth]{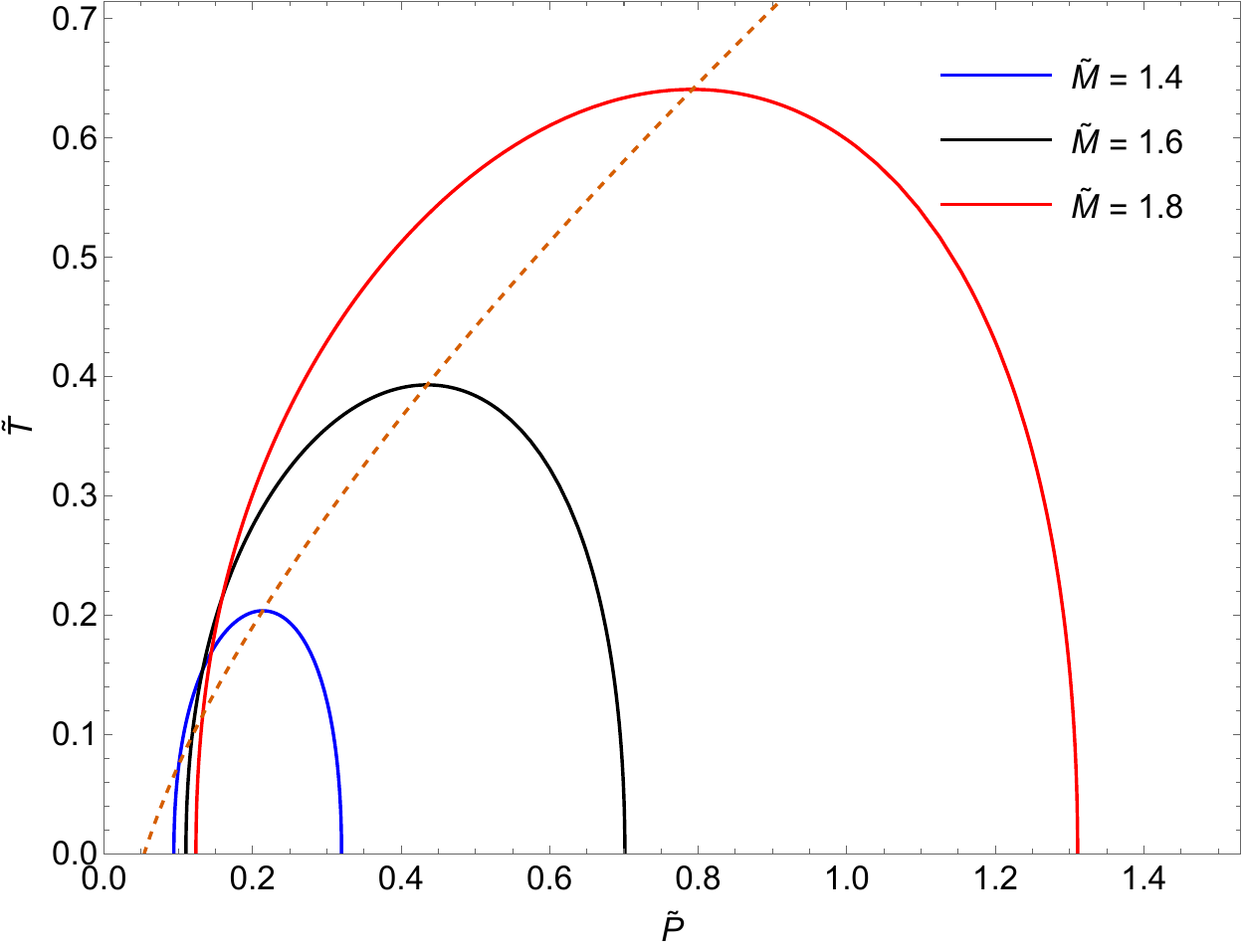}}
\subcaptionbox{$\tilde{\lambda}=-1000$}{\includegraphics[width=0.36\textwidth]{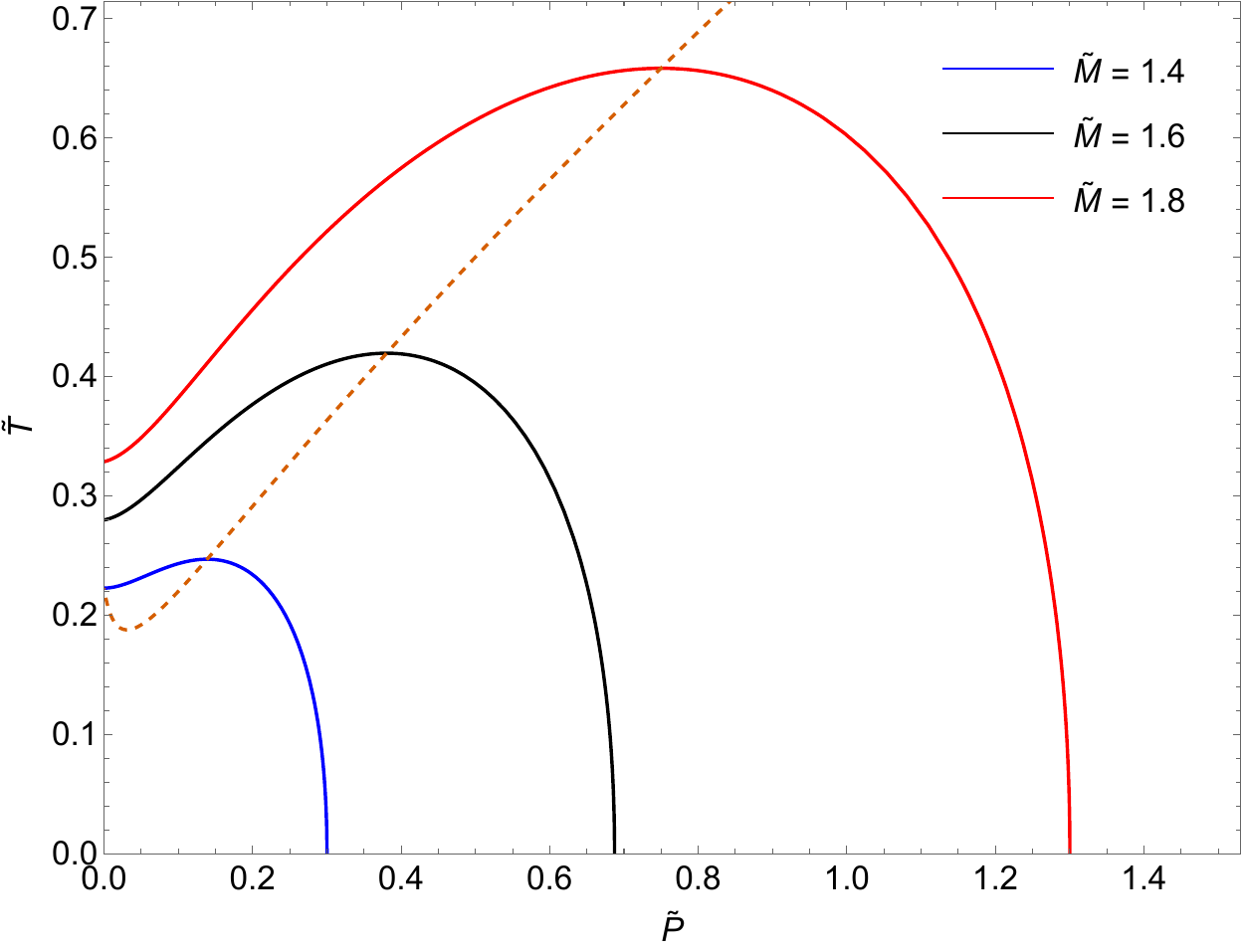}}
\caption{Isenthalpic curves for different black hole masses at fixed values of the CKG parameter. (a) Positive CKG parameter ($\tilde{\lambda}=1000$). (b) Negative CKG parameter ($\tilde{\lambda}=-1000$).}
\label{fig:10}
\end{figure*}

In addition to the CKG parameter, the black hole mass also affects the isenthalpic curves and the locations of their inversion points. Figure~\ref{fig:10} compares the isenthalpic curves for different black hole masses at fixed CKG parameters, where the brown dashed curves represent the corresponding inversion curves. For both positive and negative CKG parameters, increasing the black hole mass raises the maximum temperature and the pressure at the high-pressure endpoint of the isenthalpic curves, while shifting the inversion points toward higher temperatures and pressures. This indicates that more massive black holes can undergo isenthalpic expansion over a wider pressure range. The differences between positive and negative CKG parameters are mainly reflected in the low-pressure region. For positive CKG parameters, the black hole temperature approaches zero at a finite positive pressure, whereas for negative CKG parameters, the temperature remains finite in the limit of vanishing pressure and increases with the black hole mass. Notably, although the inversion curve in Fig.~\ref{fig:10}(b) exhibits nonmonotonic behavior, each isenthalpic curve for the selected masses intersects the inversion curve only once, and the black hole still undergoes a transition from heating to cooling.

These results indicate that the existence of a nonmonotonic inversion curve does not necessarily lead to reheating, whose occurrence also depends on the black hole mass. To determine the conditions for the existence of two inversion points, we substitute the inversion pressure~\eqref{eq38} into the mass expression~\eqref{eq8} and obtain the black hole mass at an inversion point,
\begin{align}
\label{eq42}
\tilde{M}_{i}=\frac{\tilde{r}_{i}}{6}+\frac{1}{\tilde{r}_{i}}-\frac{\tilde{\lambda}\tilde{r}_{i}^{5}}{7290}.
\end{align}
Since each isenthalpic curve corresponds to a fixed black hole mass, the number of its intersections with the inversion curve is determined by the number of solutions of Eq.~\eqref{eq42} in the positive-temperature and positive-pressure region. For negative CKG parameters, the inversion temperature is always positive within the interval $0<\tilde{r}_{i}<\sqrt{3/2}$ allowed by the positive inversion pressure condition. Therefore, the number of inversion points can be determined by examining the monotonicity of the mass function $\tilde{M}_{i}$ within this interval. Differentiating Eq.~\eqref{eq42} with respect to the inversion radius yields
\begin{align}
\label{eq43}
\frac{{\rm d}\tilde{M}_{i}}{{\rm d}\tilde{r}_{i}}=\frac{1}{6}-\frac{1}{\tilde{r}_{i}^{2}}-\frac{\tilde{\lambda}\tilde{r}_{i}^{4}}{1458}.
\end{align}
For $\tilde{\lambda}<0$, the second derivative of $\tilde{M}_{i}$ is always positive, and hence its first derivative increases monotonically with the inversion radius. In the limit $\tilde{r}_{i}\to0^{+}$, the derivative in Eq.~\eqref{eq43} tends to negative infinity, while at the zero-pressure inversion radius $\tilde{r}_{i}=\sqrt{3/2}$, it takes the value $-(\tilde{\lambda}+324)/648$. Therefore, for $-324\leq\tilde{\lambda}<0$, the mass function $\tilde{M}_{i}$ decreases monotonically, whereas for $\tilde{\lambda}<-324$, it exhibits a unique minimum in the positive-pressure region. Notably, this condition coincides with that for the emergence of nonmonotonic behavior in the inversion curve.

Let $\tilde{M}_{\min}=\tilde{M}_{i}(\tilde{r}_{m})$ denote the minimum of the mass function $\tilde{M}_{i}$, where $\tilde{r}_{m}$ is determined by ${\rm d}\tilde{M}_{i}/{\rm d}\tilde{r}_{i}=0$, and let $\tilde{M}_{\max}$ denote the mass corresponding to the zero-pressure inversion radius. Since $\tilde{M}_{i}$ decreases monotonically before reaching its minimum and increases monotonically thereafter, the conditions for two distinct inversion points at positive pressures along a single isenthalpic curve are
\begin{align}
\label{eq44}
\tilde{\lambda}<-324,\quad
\tilde{M}_{\min}<\tilde{M}<\tilde{M}_{\max},
\end{align}
where $\tilde{M}_{\max}=\tilde{M}_{i}(\sqrt{3/2})=5/(2\sqrt{6})-(\sqrt{6}\tilde{\lambda}/6480)$. This result shows that a nonmonotonic inversion curve is a necessary condition for the existence of two inversion points, while the black hole mass determines whether the isenthalpic curve intersects the inversion curve twice.

To understand the relation between the two inversion points and the reheating phenomenon, we substitute the isenthalpic pressure in Eq.~\eqref{eq41} into the expression for the Joule-Thomson coefficient and obtain
\begin{align}
\label{eq45}
\tilde{\mu}
=\frac{2}{\pi\tilde{r}\tilde{T}}
\left[\tilde{M}-\tilde{M}_{i}(\tilde{r})\right],
\end{align}
where $\tilde{M}_{i}(\tilde{r})$ is obtained by replacing the inversion radius in Eq.~\eqref{eq42} with the horizon radius along the isenthalpic curve. In the positive-temperature region, the sign of the Joule-Thomson coefficient is determined by the difference between the black hole mass and the mass function $\tilde{M}_{i}$. When the conditions in Eq.~\eqref{eq44} are satisfied, $\tilde{M}-\tilde{M}_{i}(\tilde{r})$ changes from negative to positive and then back to negative as the horizon radius increases during isenthalpic expansion. Consequently, the black hole undergoes three successive stages of heating, cooling, and reheating. Thus, the CKG parameter allows for the existence of multiple inversion points by modifying the monotonic behavior of $\tilde{M}_{i}$, whereas the black hole mass determines whether such unconventional expansion behavior occurs.

\begin{figure}[htbp]
\centering
\includegraphics[width=0.43\textwidth]{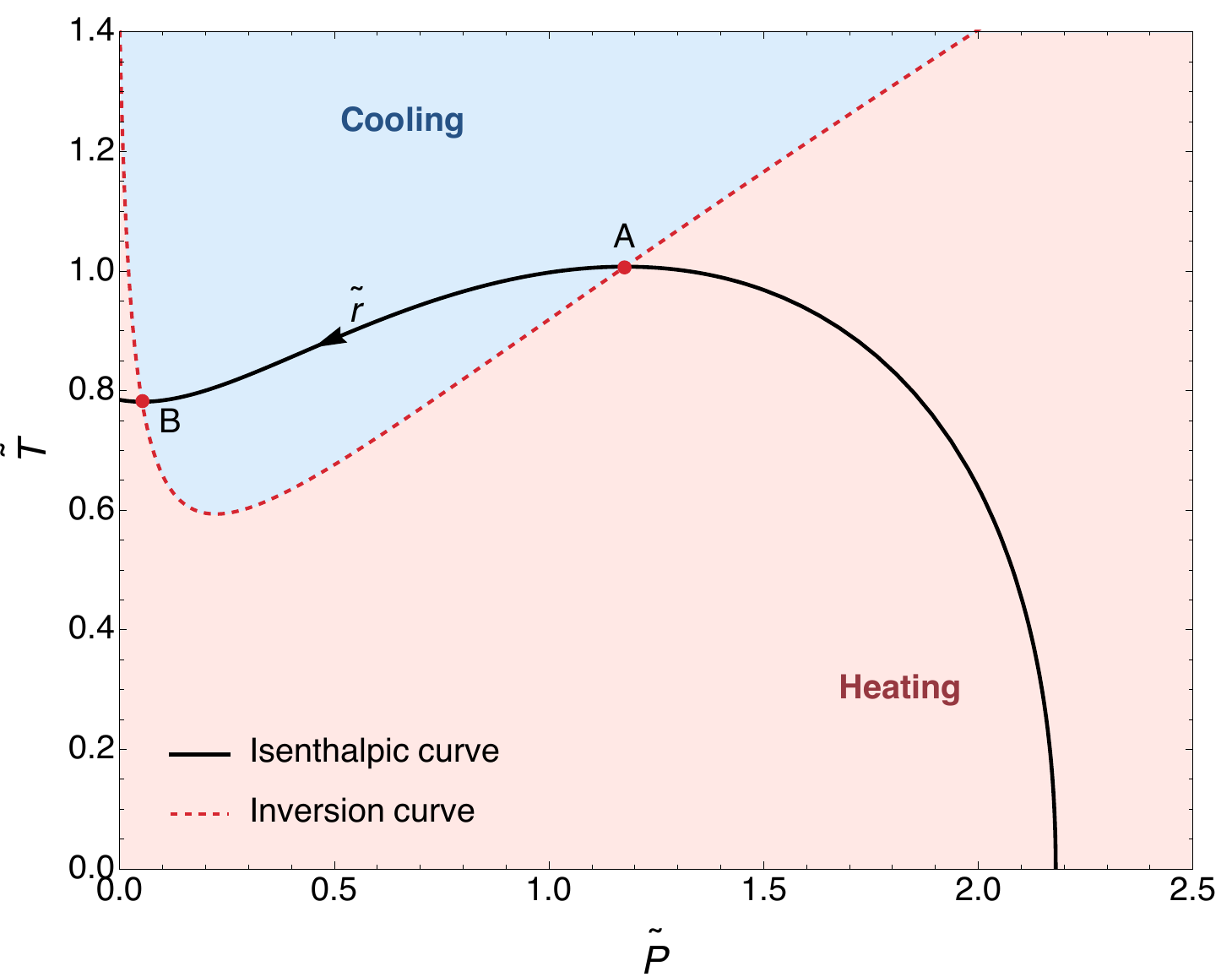}
\caption{Isenthalpic and inversion curves for $\tilde{M}=2$ and $\tilde{\lambda}=-7000$. The blue and red shaded regions represent the cooling and heating regions, respectively. Points A and B denote the two inversion points, and the arrow indicates the direction of isenthalpic expansion.}
\label{fig:9}
\end{figure}
To illustrate the above analytical results, Fig.~\ref{fig:9} shows the isenthalpic expansion for $\tilde{M}=2$ and $\tilde{\lambda}=-7000$, where the blue and red shaded regions correspond to cooling and heating, respectively. For the selected CKG parameter, two inversion points exist within the mass range $1.68587<\tilde{M}<3.66667$. Therefore, $\tilde{M}=2$ satisfies the conditions given in Eq.~\eqref{eq44}. Unlike the cases with a single inversion point shown in Fig.~\ref{fig:10}, the isenthalpic curve intersects the inversion curve at two distinct points, A and B. As the pressure decreases along the isenthalpic curve, the dimensionless horizon radius $\tilde{r}=r_h/Q$ increases in the direction indicated by the arrow. The black hole initially heats up and reaches a local maximum in temperature at point A. As the pressure decreases further, the black hole enters the cooling region. The horizon continues to expand, and the positive CKG contribution to the temperature grows as $\tilde{r}^{3}$ according to Eq.~\eqref{eq41}. At point B, the increase in this contribution offsets the decrease in the remaining temperature terms, and the temperature reaches a local minimum. Beyond point B, the increase in the CKG contribution drives the temperature upward as the pressure continues to decrease. The black hole thus undergoes successive stages of heating, cooling, and reheating. Multiple inversion points have also been reported for black holes in quasitopological electrodynamics and for quantum-corrected black holes with multibranch inversion curves~\cite{2206.06018,2504.06907}. In the present case, both inversion points lie on the same nonmonotonic inversion curve. These results show that the CKG correction can lead to reheating during isenthalpic expansion even in the parameter regime where the conventional small-large black hole phase transition is absent.

\section{Conclusions and discussion}
\label{sec:conclusion}

In this work, we have investigated the thermodynamic phase transitions, critical behavior, and Joule-Thomson expansion of a charged black hole in CKG. We find that candidate critical points with positive temperature and pressure exist only for $-4<\tilde{\lambda}\leq1$. For $0<\tilde{\lambda}<1$, the system admits two candidate critical branches with distinct physical properties. The small-radius branch corresponds to the critical endpoint of the conventional small/large black hole phase transition, whereas the large-radius branch limits the existence of locally stable large black holes. The two branches merge at $\tilde{\lambda}=1$, where the critical isotherm develops a quartic minimum and the stability structure required for phase coexistence disappears. Negative CKG parameters, by contrast, reduce the pressure range of the conventional phase transition. Despite these modifications, the conventional critical points remain in the mean-field universality class.

For Joule-Thomson expansion, positive CKG parameters lower the inversion temperature, while negative ones raise it. The positive-temperature inversion curve develops a nonzero lower pressure bound for $\tilde{\lambda}>108$ and becomes nonmonotonic for $\tilde{\lambda}<-324$. We analytically establish the conditions for the existence of two inversion points along a single isenthalpic curve. Within the corresponding mass range, the black hole undergoes successive stages of heating, cooling, and reheating. Unlike the multiple-branched inversion curves reported for black holes in quasitopological electrodynamics and quantum-corrected black holes~\cite{2206.06018,2504.06907}, the two inversion points obtained here lie on a single-valued, nonmonotonic inversion curve.

Our results differ from those of Ghaffari and Luciano~\cite{2505.06560}, who found that negative CKG parameters can destabilize large charged black holes. This difference may be related to the definitions of thermodynamic pressure and temperature used in the two analyses. By treating the cosmological constant and the CKG parameter as independent thermodynamic variables, we obtain an extended first law in which the temperature conjugate to the entropy agrees with the Hawking temperature. In both the phase structure and Joule-Thomson expansion, the CKG correction becomes increasingly important as the horizon grows because its contribution to the temperature scales as $-\lambda r_h^3$. For positive $\lambda$, this correction can cause the temperature to decrease with increasing horizon radius at fixed pressure, leading to an additional locally unstable branch. For negative $\lambda$, the correction raises the temperature and grows as the horizon expands during isenthalpic depressurization. For a suitable range of enthalpies, this effect leads to reheating at low pressure, even when the conventional critical point associated with the small--large black hole phase transition is absent.

\bibliographystyle{apsrev4-2}
\bibliography{template}

\end{document}